\documentclass[twocolumn]{aastex631}

\usepackage{comment}
\usepackage{rotating}
\usepackage{ulem}
\usepackage{amsmath}
\usepackage{soul}
\usepackage{multirow}
\usepackage{indentfirst} 
\usepackage[caption=false]{subfig}
\usepackage{graphicx}
\usepackage{amssymb}
\usepackage{bm}
\usepackage{soul}
\usepackage{hyperref}  % 如果使用了hyperref
\usepackage{xcolor}

\newcommand{\temponest}{\textsc{temponest}~}

\graphicspath{{./}{figures/}}

\begin{document}
\shorttitle{Timing of M13 pulsars}
\shortauthors{Wang, Liu et al.}

%\title{Detailed precision timing analysis of millisecond pulsars in Globular Cluster M13}

\title{Millisecond pulsars in M13: timing analysis, propagation effects and properties of the cluster}

\author[0000-0003-0757-3584]{Lin Wang$^{\ast}$}
\affiliation{State Key Laboratory of Radio Astronomy and Technology, Shanghai Astronomical Observatory, CAS, 80 Nandan Road, Shanghai 200030, P. R. China}

\author[0000-0002-2953-7376]{Kuo Liu$^{\dag}$}
\affiliation{State Key Laboratory of Radio Astronomy and Technology, Shanghai Astronomical Observatory, CAS, 80 Nandan Road, Shanghai 200030, P. R. China}

\author{Jumei Yao}
\affiliation{ State Key Laboratory of Radio Astronomy and Technology, Xinjiang Astronomical Observatory, CAS, 150 Science 1-Street, Urumqi, Xinjiang, 830011, P. R. China}

\author{Polina Usynina}
\affiliation{Sternberg Astronomical Institute, Moscow State University, Universitetsky pr., 13, Moscow 119234, Russia}
\affiliation{State Key Laboratory of Radio Astronomy and Technology, Shanghai Astronomical Observatory, CAS, 80 Nandan Road, Shanghai 200030, P. R. China}

\author[0000-0002-6955-8040]{Natalia Porayko}
\affiliation{Max-Planck-Institut f\"{u}r Radioastronomie, Auf dem H\"{u}gel 69, 53121, Bonn, Germany}

\author[0000-0002-3118-5963]{Siyuan Chen}
\affiliation{State Key Laboratory of Radio Astronomy and Technology, Shanghai Astronomical Observatory, CAS, 80 Nandan Road, Shanghai 200030, P. R. China}

\author{Wu Jiang}
\affiliation{State Key Laboratory of Radio Astronomy and Technology, Shanghai Astronomical Observatory, CAS, 80 Nandan Road, Shanghai 200030, P. R. China}

\author[0000-0001-6956-6553]{Bo Peng}
\affiliation{National Astronomical Observatories, Chinese Academy of Sciences
20A Datun Road, Chaoyang District, Beijing 100101, P. R. China}
\affiliation{Department of Astronomy and Institute of Interdisplinary Studies, Hunan Normal University
Changsha, Hunan 410081, P.R. China}

\author[0009-0007-6770-5899]{Yaowei Li}
\affiliation{Department of Physics, School of Physics and Electronics, Hunan Normal University, Changsha 410081, P.R. China}

\author[0000-0003-0713-6640]{Yang Liu}
\affiliation{State Key Laboratory of Radio Astronomy and Technology, Shanghai Astronomical Observatory, CAS, 80 Nandan Road, Shanghai 200030, P. R. China}

\author{Feifei Kou}
\affiliation{State Key Laboratory of Radio Astronomy and Technology, Xinjiang Astronomical Observatory, CAS, 150 Science 1-Street, Urumqi, Xinjiang, 830011, P. R. China}

\author[0000-0001-7771-2864]{Zhichen Pan}
\affiliation{Guizhou Radio Astronomical Observatory, Guizhou University, Guiyang 550025, P. . China}
\affiliation{National Astronomical Observatories, Chinese Academy of Sciences, 20A Datun Road, Chaoyang District, Beijing 100101, P. R. China}
\affiliation{College of Astronomy and Space Sciences, University of Chinese Academy of Sciences, Beijing 100049, P. R. China}

\author[0000-0001-6051-3420]{Dejiang Yin}
\affiliation{College of Physics, Guizhou University, Guiyang 550025, P. R. of China}

\author[0000-0002-4292-9614]{Ye-Zhao Yu}
\affiliation{Qiannan Normal University for Nationalities, No. 5, Middle Section of Jianjiang Avenue, Duyun, Guizhou, 558000, P. R. China}
\affiliation{Qiannan Key Laboratory of Radio Astronomy, No. 5, Middle Section of Jianjiang Avenue, Duyun, Guizhou, 558000, P. R. China}

\footnote{$\ast$ wanglin@shao.ac.cn}
\footnote{$\dag$ liukuo@shao.ac.cn}

\begin{abstract}
We present a detailed study of eight millisecond pulsars (MSPs) in the globular cluster M13, based on 6.7 years of observations with the Five‑hundred‑meter Aperture Spherical Telescope (FAST). Using polarization profiles, we measure their rotation measures (RMs) and derive their line‑of‑sight (LoS) magnetic field strengths toward the cluster. Differential RM and DM measurements suggest a weak internal magnetic environment, with field strength differences below \(0.3\,\mu\)G between pulsars. Our Bayesian timing analysis significantly improves upon previous ephemerides, providing precise spin, astrometry and orbital parameter measurements for M13A through M13I (excluding M13H). We detect substantial higher‑order orbital frequency derivatives for the black‑widow system M13E, indicating ongoing orbital evolution. The LoS accelerations of the M13 pulsars favour a cluster potential model with a velocity dispersion of 8.8\,km/s, also consistent with that estimated from their proper motions. Scintillation analysis of M13A and M13C yields average scintillation bandwidths of $12.9\pm4.4$\,MHz and $9.3\pm3.0$\,MHz, respectively, implying a strong scattering scenario. The inferred upper limits on the screen‑to‑pulsar distances, $600\pm60$\,pc and $972\pm102$\,pc, are consistent within $4\sigma$, suggesting a common scattering structure with anisotropic effects potentially reconciling the difference in screen locations. Additionally, we discuss the large spin‑period derivative of M13I, suggesting either an energetic pulsar or a third body in the neighbourhood. Collectively, these results demonstrate the power of multi‑pulsar studies in a GC for probing cluster dynamics, magnetic fields, and the interstellar medium.
\end{abstract}


\section{Introduction} \label{sec:intro}

%Globular cluster (GC) M13 is located in the halo of our Galaxy, with $\alpha = 250.422^\circ$, $\delta = 36.46^\circ$, corresponding to Galactic coordinates $l = 57.10^\circ$, $b = 49.3^\circ$. It is a low-metallicity cluster with [Fe/H] $\approx -1.50$ to $-1.61$ \citep{2005CM,1998GFD}. 
%M13 formed at an early cosmic epoch, with an age of approximately 12 Gyr \citep{1998GFD}, and experienced only a brief, early burst of star formation, resulting in a chemically ``frozen'' state. Some theories suggest that gas is stripped from GCs by stellar winds from supernovae \citep{2015CFC}. Furthermore, because the mass of a GC is much smaller than that of its host galaxy (the Milky Way), it cannot accrete new gas through gravitational accretion \citep{2007LDM}. As a result, these clusters are expected to contain almost no gas. 
%The old age that makes M13 a chemical ``fossil'' also enables another remarkable feature. Because of its dense stellar environment, M13 hosts a large population of millisecond pulsars (MSPs) \citep{1987Natur.328..399L}. These MSPs are old neutron stars that have been spun up to rapid rotation rates through mass accretion from companion stars. Observations also show that the volume density of MSPs in globular cluster cores is several times higher than in the Galactic disk \citep{1987Natur.328..399L}.

A globular cluster (GC) is a gravitationally bound spherical stellar system containing a large number of ancient stars, typically found in the halo of a galaxy \citep{cf+2005,freire2013}. The angular diameters of GCs are typically a few arcminutes, and their distances from Earth range from several to tens of kiloparsecs (kpc)\citep{harriscat2010}. It is generally accepted that GCs formed at an early cosmic epoch, with a typical age of approximately 13 Gyr \citep{harris1998}, and experienced only a brief, early burst of star formation, resulting in a chemically ``frozen'' state. Some theories suggest that gas is stripped from GCs by stellar winds from supernovae \citep{2015CFC}. Furthermore, because the mass of a GC is much smaller than that of its host galaxy (e.g., the Milky Way), it is not able to accrete new gas through gravitational accretion \citep{2007LDM}. As a result, these clusters are expected to contain almost no gas. However, whether this assumption is true remains an open question. Currently, there are almost no direct methods to measure the gas content in GCs, but pulsars residing within them can serve as probes to attempt to measure this gas\citep{fkl+01,apr+2018}.

Pulsars in GCs also serve as powerful probes for investigating pulsar-cluster interactions \citep{1992phinney} and for studying the intrinsic properties of these extreme pulsar objects \citep{jcj+2006}. Pulsar timing, the precise measurement of pulse times-of-arrival (TOAs) from rapidly rotating neutron stars, enables such investigations \citep{lk04}. Timing campaigns of numerous GC pulsars have revealed that they exhibit distinct characteristics compared to those in Galactic disk . For instance, a higher fraction of binary systems and millisecond pulsars (MSPs) has been found in GCs \footnote{\url{https://www3.mpifr-bonn.mpg.de/staff/pfreire/GCpsr.html}}. Furthermore, timing analyses of some MSPs in GCs have measured significant higher-order derivatives of the spin frequency. For instance, \citet{frk+17} studied 25 pulsars in the GC 47 Tucanae and measured the mean gravitational potential of the cluster as well as the gravitational perturbations from surrounding stellar bodies. Through timing studies of multiple pulsars within the same GC, the interactions between pulsars and the cluster environment can be effectively explored.

Pulsars can serve as probes of ionized gas within GCs through other complementary means. For example, Faraday rotation measurements, derived from the polarization and rotation measures (RM) of multiple pulsars in a cluster, can be used to reconstruct the magnetic field structure on arcsecond scales. \citet{Abbate2020} observed pulsars in the GC 47 Tucanae, which is located in the Galactic halo, and detected RM variations on arcsecond scales, revealing a large component of the magnetic field parallel to the line of sight (LoS) intrinsic to the GC. This gradient is oriented perpendicular to the Galactic disk. \citet{Abbate2020} proposed that the origin of this magnetic field gradient lies within 47 Tucanae itself and is amplified through interaction with the Galactic wind, supporting the existence of a magnetized outflow that extends from the Galactic disk to the halo and interacts with the GC. However, \citet{apr+2023} later updated results using Meerkat observations and reported an upper limit on the magnetic field of 1~$\mu$G.

Additionally, pulsar scintillation provides an important and effective means of probing the properties of the ionized medium along the LoS to pulsar signals \citep{rb+1968,s+1968,crs+06,wms+04}. The autocorrelation function (ACF) of the dynamic spectrum is commonly used to characterize three key scintillation parameters including the scintillation timescale, the scintillation bandwidth, and the frequency drift rate. These parameters reflect the characteristic scale and turbulence of the dominant ionized medium \citep{Bhat1999}. \citet{Stinebring2001} first detected scintillation arcs in the secondary spectra of four pulsars, revealing the presence of a thin-screen-like scattering medium. When combined with the distance and proper motion of the pulsar, the location of this scattering screen can be determined. Importantly, although the LoS from Earth to different pulsars within the same GC are very closely aligned, they still exhibit small but measurable differences in their scintillation properties. By comparing the differences in scintillation arc curvature among multiple pulsars, we can precisely determine the three-dimensional location of the scattering screen along the Earth--cluster LoS. Moreover, if unresolved gas remains in the cluster center, inhomogeneities in its electron density would introduce additional scintillation and scattering effects. Therefore, multiple pulsars situated at different positions within the cluster can help disentangle the contributions of local (intra-cluster) scattering from those of the interstellar medium (ISM) external to the GC \citep{apr+2018}.

M13 is a low-metallicity cluster with [Fe/H] $\approx -1.50$ to $-1.61$ \citep{2005CM,1998GFD}. It locates in the halo of our Galaxy, with celestial coordinates (J2000) of $\alpha = 250.422^\circ$, $\delta = 36.46^\circ$, corresponding to Galactic coordinates $l = 57.01^\circ$, $b = 49.91^\circ$ \citep{harriscat2010}. The location of M13 is within the zenith angle of $26^\circ$ of Five-hundred-meter Aperture Spherical Telescope (FAST), and the cluster hosts several bright pulsars (5 pulsars by 2017), making it an excellent target for FAST observations. Since 2017, we have been conducting observations of M13 with FAST, first with the ultra-wide-band receiver which led to the discovery of M13F (PSR J1641+3627F). A subsequent monitoring campaign was carried out using the 19-beam receiver of FAST with nearly monthly observations. These early results were summarized in \citet{wps+20}, which reported on phase-connected timing solutions for M13A through M13F and identified M13E as an eclipsing black widow (BW) pulsar. From our later observing campaign, three more MSPs, namely M13G, M13H and M13I were discovered \citet{ywz+25,lwq+25}. 

In this paper, we present a detailed study for 8 pulsars in M13, based on observations spanning 6.7 years with FAST. The observation and data reduction procedures are described in Section~\ref{sec:oa}. In Section~\ref{sec:results}, we present the main results of this work, including pulse polarization profiles (Section~\ref{ssec:profile}), scintillation properties (Section~\ref{ssec:scin}), and timing analysis (Section~\ref{ssec:timing}). A discussion of our results is provided in Section~\ref{sec:diss}, and we conclude in Section~\ref{sec:con}.

% the scintillation of M13, reprocessing and new discoveries and their timing.
%The scattering screen between us and M13 will lead the modulation 
%of apparent pulsar intensities due to scintillation effects (e.g., Zhang et al. 2023).
%The know six pulsars in M13 have been seen to exhibit significant variations in flux density
%, and no significant correlation is found between any pulsar pair reported in previous work (Wang et al. 2020).
%The nondetections of those pulsars are most likely attributable to interstellar scintillation (Wang et al. 2020).
%The binary pulsars were proposed to dominate the pulsar population in M13 due to a low stellar encounter rate per binary
%(Verbunt \& Freire 2014).
%Considering the effects of potential scintillation and/or eclipse, we do not know at what orbital phase the pulsar signal would be detectable for a new possibly pulsar.
%By the end of 2023, more than 50 observations of M13 had been carried out by the FAST. 
%Therefore, it is promising to yield new pulsars by performing a reprocessing of the previous archival data and recent observations for M13.
%

\section{Observation and analysis} \label{sec:oa}
% As a priority target for the early phase of the FAST Globular Cluster survey, M13 has been observed by FAST since 2017.

\subsection{Observation} \label{ssec:obs}

We have been conducting regular observations of M13 with FAST since 2017. Results from observations up to 2020 were reported in \citet{wps+20}, and the monitoring campaign has continued since then at a cadence of approximately once per month. These observations employ the FAST 19-beam receiver, which covers a frequency range of 1.0--1.5\,GHz, with an effective bandwidth of approximately 1.05--1.45\,GHz. The observations were carried out in either \texttt{Tracking} or \texttt{SwiftCalibration} mode; the latter allows a rapid offset of the telescope pointing between the target and a position with a small offset \footnote{A description of the FAST observation modes is available at \url{https://fast.bao.ac.cn/cms/article/24/}}. During each session, the central beam was pointed toward the center of M13 \citep{harriscat2010}\footnote{\url{https://physics.mcmaster.ca/~harris/mwgc.dat}}, and only data from the central beam were recorded. At the start of each observation, a 1-minute noise-diode signal with a 0.2\,s period was injected for polarization calibration. Digitization, channelization, and packetization of the received pulsar signal were performed using the ROACH2 backend, producing search-mode PSRFITS-format data with 4096 frequency channels, each of width 0.122\,MHz, and a sampling time of 49.152 \(\mu\)s \citep{2019SCPMA..6259502J}.

\subsection{Data preprocessing} \label{ssec:cal}

Pulsar data were folded using their ephemerides reported in \citet{wps+20,ywz+25,lwq+25}, while noise-diode data were folded according to their respective periods. Both folding procedures were carried out using the \textsc{DSPSR} software package \citep{dspsr2011}. The resulting integrated profile data initially comprised 4096 frequency channels, 1024 phase bins per period, and 1-minute integration intervals. We then used the \texttt{paz} and \texttt{pazi} routines in the \textsc{psrchive} software package \citep{psrchive} to remove the sidebands (covering 1.0–-1.05 GHz and 1.45–-1.5 GHz, respectively) and to excise narrow-band and impulse radio frequency interference. Polarization calibration for each observation was performed using the \texttt{pac} routine, based on noise-diode scans taken prior to each epoch. Following calibration, the data were time-scrunched to 30-minute intervals, with further adjustments to phase bins and frequency channels depending on pulsar brightness and analysis objectives. Specifically, for rotation measure (RM) measurements, we used 256 phase bins and 16 frequency channels for all pulsars. For timing analysis, the data were reduced to 256 phase bins and 4 frequency channels for M13A, B, C, and D, and to 128 phase bins and 4 frequency channels for M13E, F, G, and I.

For each pulsar, a frequency-resolved template profile was constructed using the same number of frequency channels, based on the epoch observations with the highest signal-to-noise ratio (S/N) for subsequent timing analysis. The template was then smoothed with a set of wavelet functions using the \texttt{psrsmooth} routine to suppress radiometer noise in the profile data. TOAs were measured from the integrated profiles using the \texttt{pat} routine in \textsc{psrchive} software package. We employed the standard template-matching method \citep{tay92}, with uncertainties estimated via the Markov-Chain Monte Carlo implementation within \texttt{pat} \citep{vlh+16}. 
%For each pulsar, a frequency-resolved template profile was constructed using the same number of frequency channels, based on the epoch observations with the highest signal-to-noise ratio (S/N). The template was then smoothed with a set of wavelet functions using the \texttt{psrsmooth} routine to suppress radiometer noise in the profile data.

\section{Results} \label{sec:results}

\subsection{Emission properties and rotation measure of M13 pulsars}\label{ssec:profile}

\begin{figure*}
\centering
\leavevmode
\subfloat{
        \label{fig3a}\includegraphics[width=0.3\textwidth]{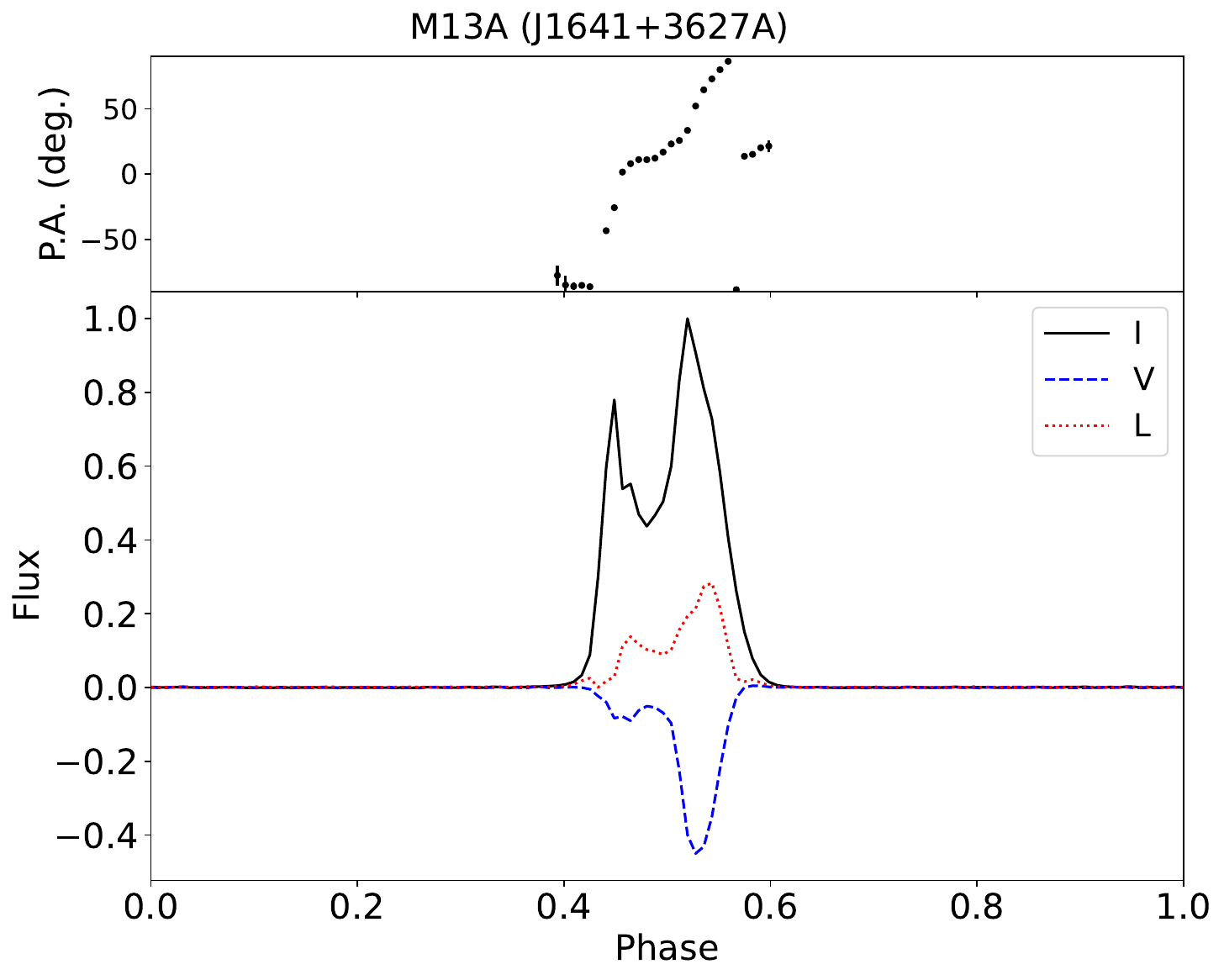}
}
\subfloat{
        \label{fig3a}\includegraphics[width=0.3\textwidth]{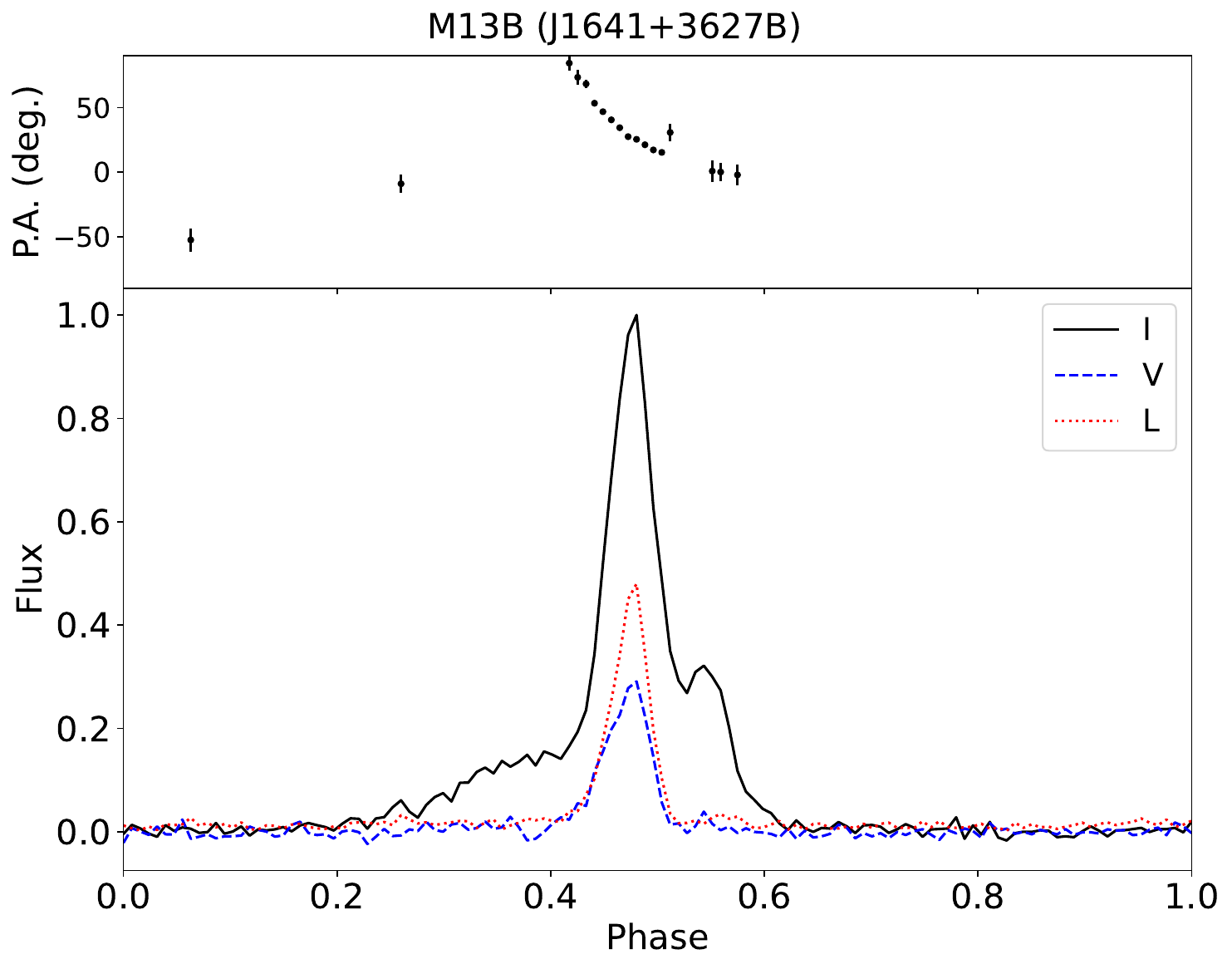}
}
\subfloat{
        \label{fig3a}\includegraphics[width=0.3\textwidth]{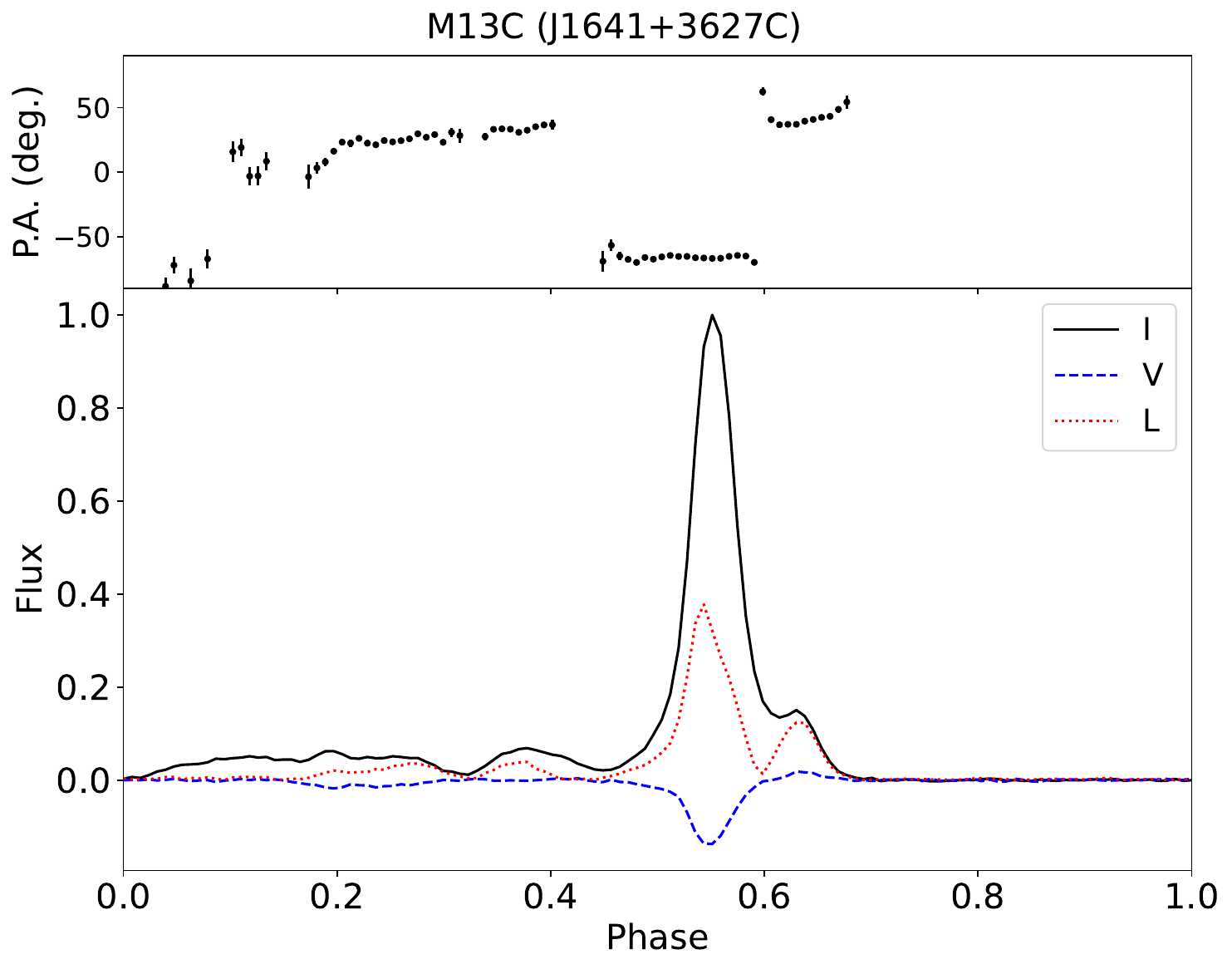}
}
\quad
\subfloat{
        \label{fig3a}\includegraphics[width=0.3\textwidth]{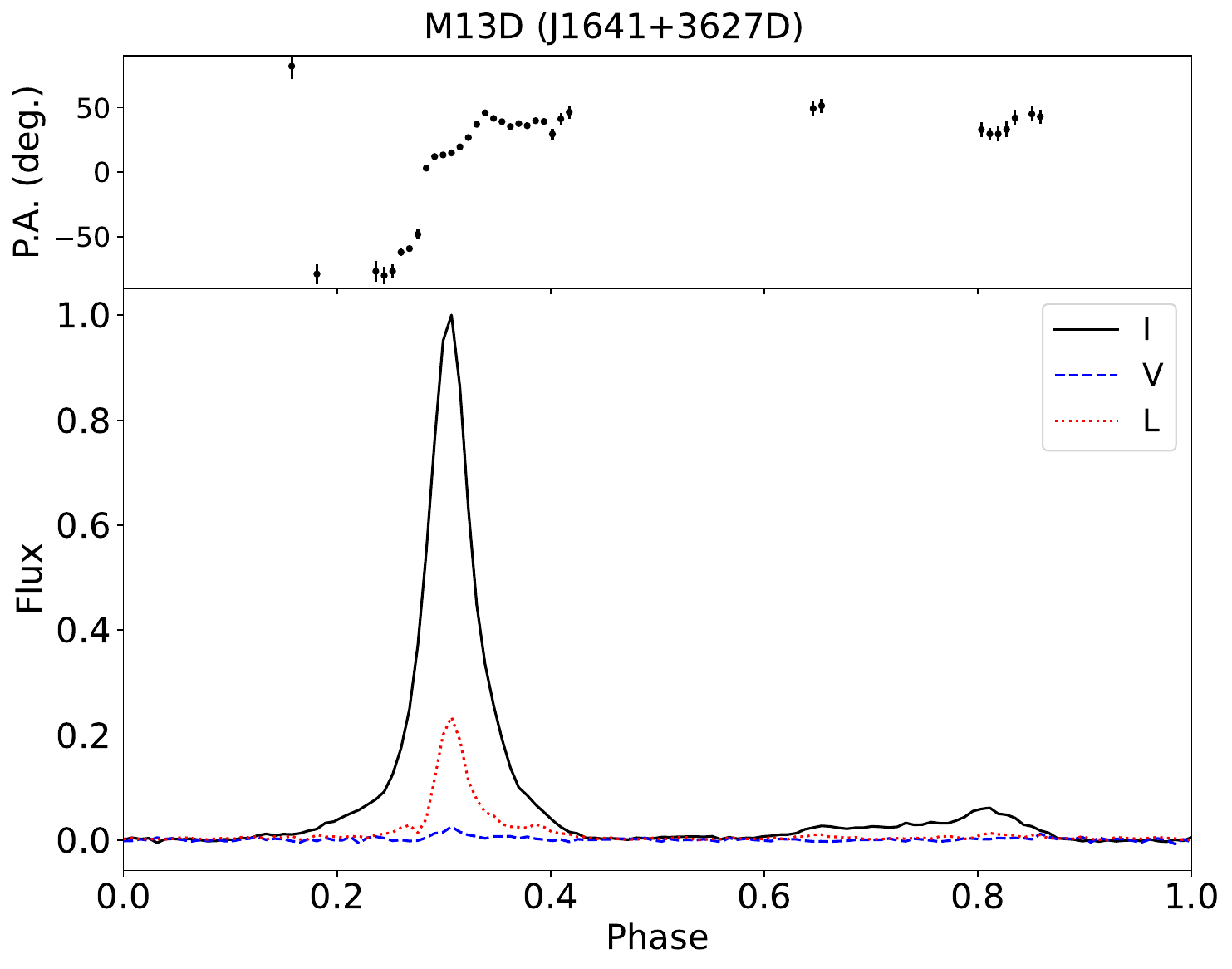}
}
\subfloat{
        \label{fig3a}\includegraphics[width=0.3\textwidth]{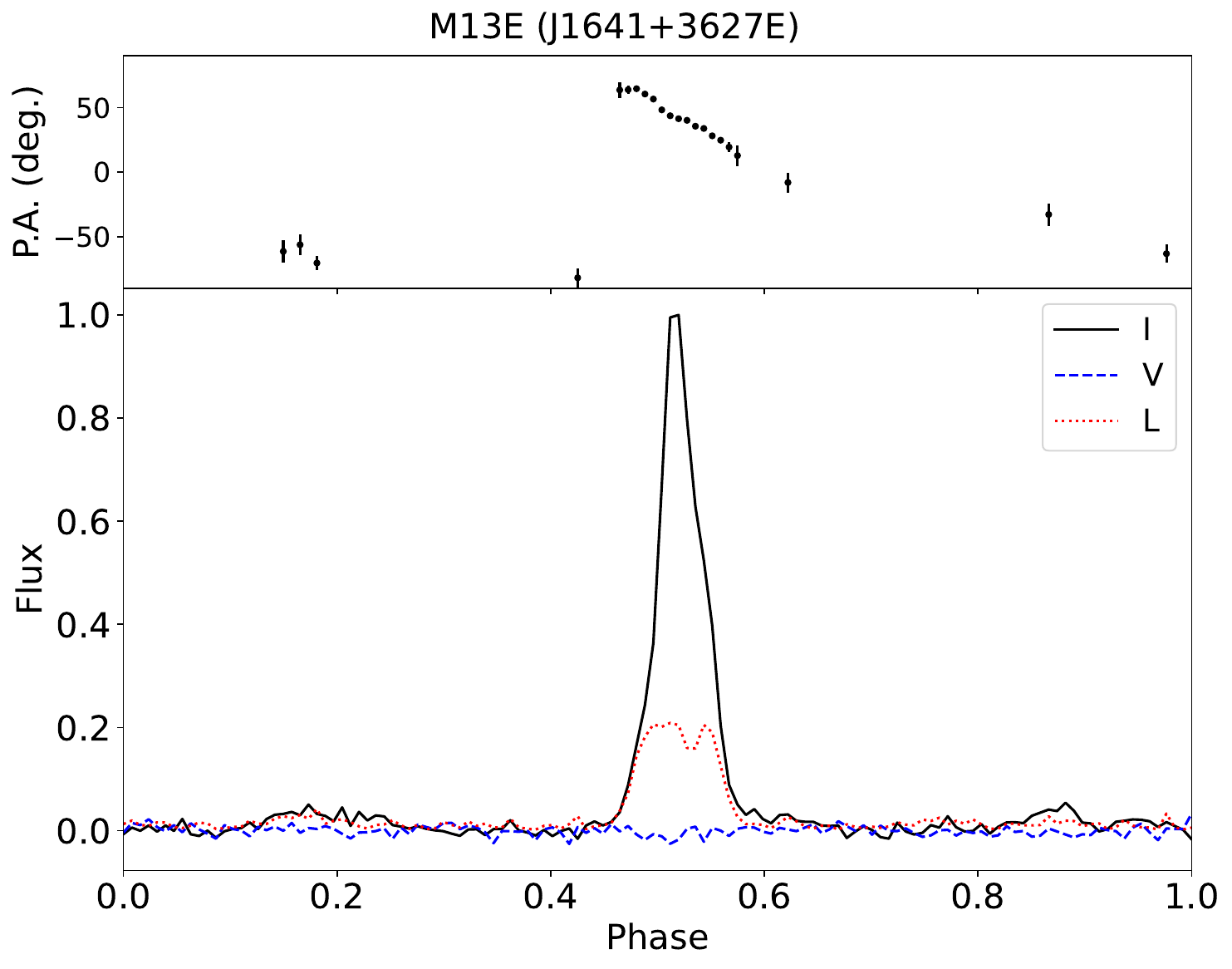}
}
\subfloat{
        \label{fig3a}\includegraphics[width=0.3\textwidth]{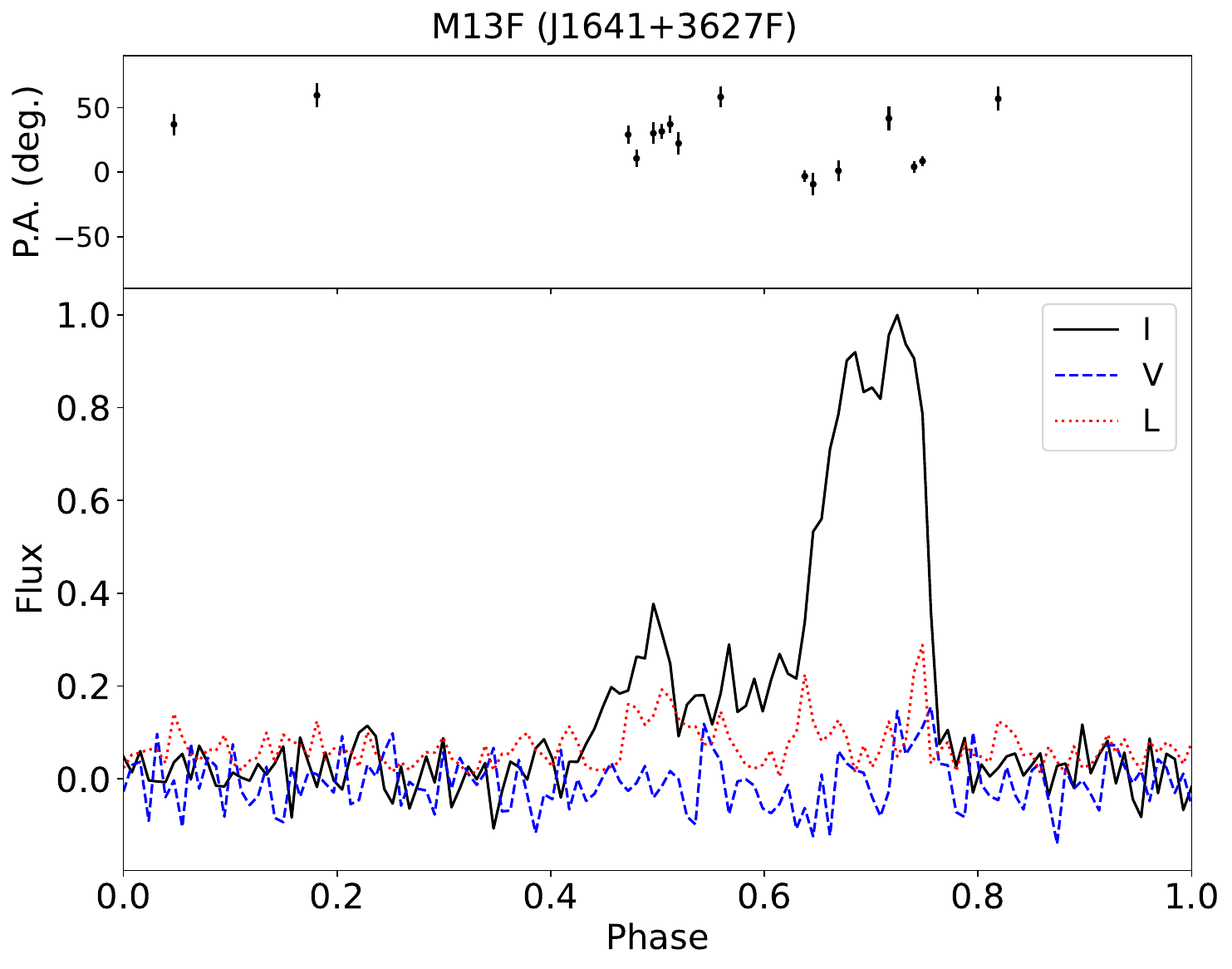}
}
\quad
\subfloat{
        \label{fig3a}\includegraphics[width=0.3\textwidth]{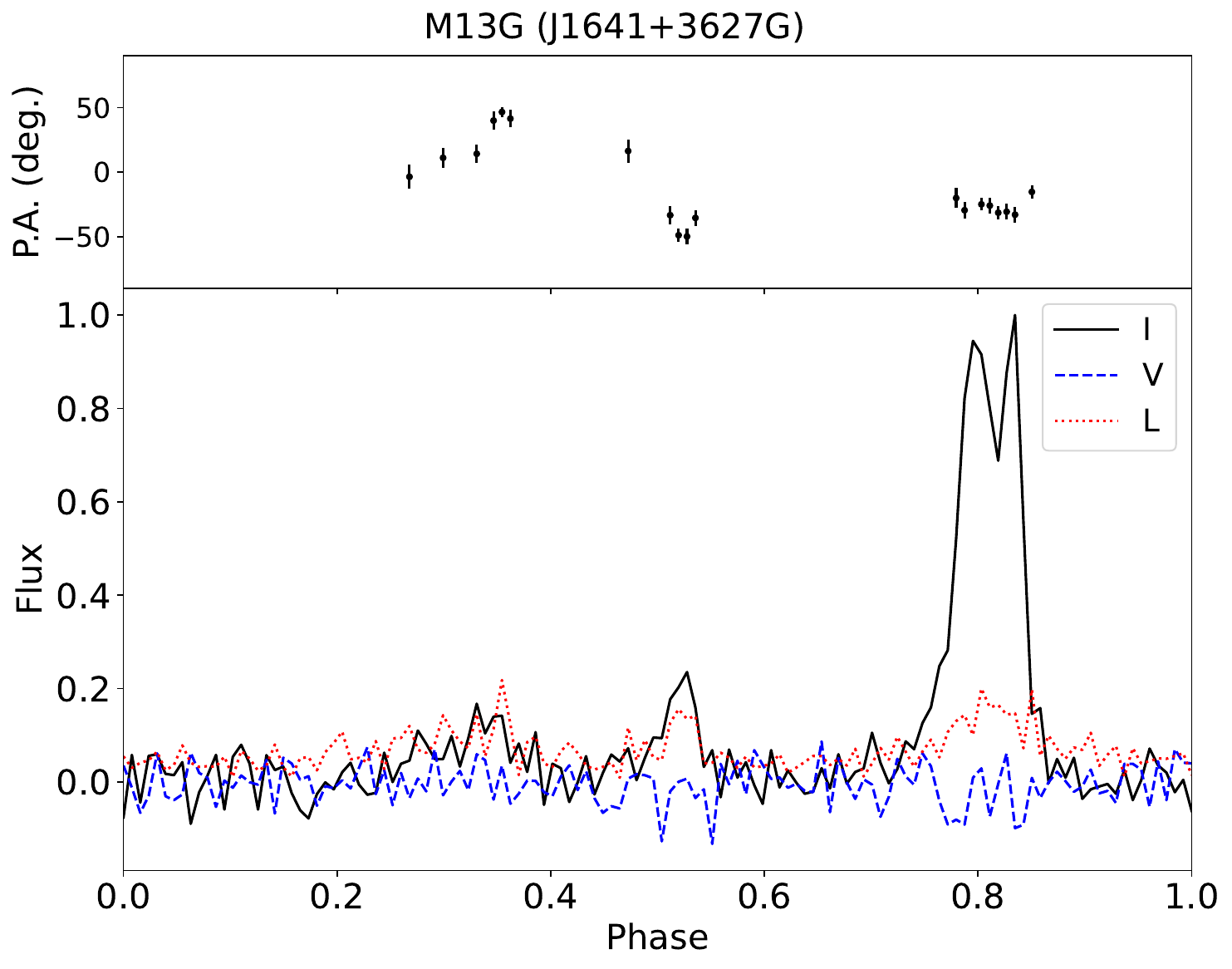}
}
\subfloat{
        \label{fig3a}\includegraphics[width=0.3\textwidth]{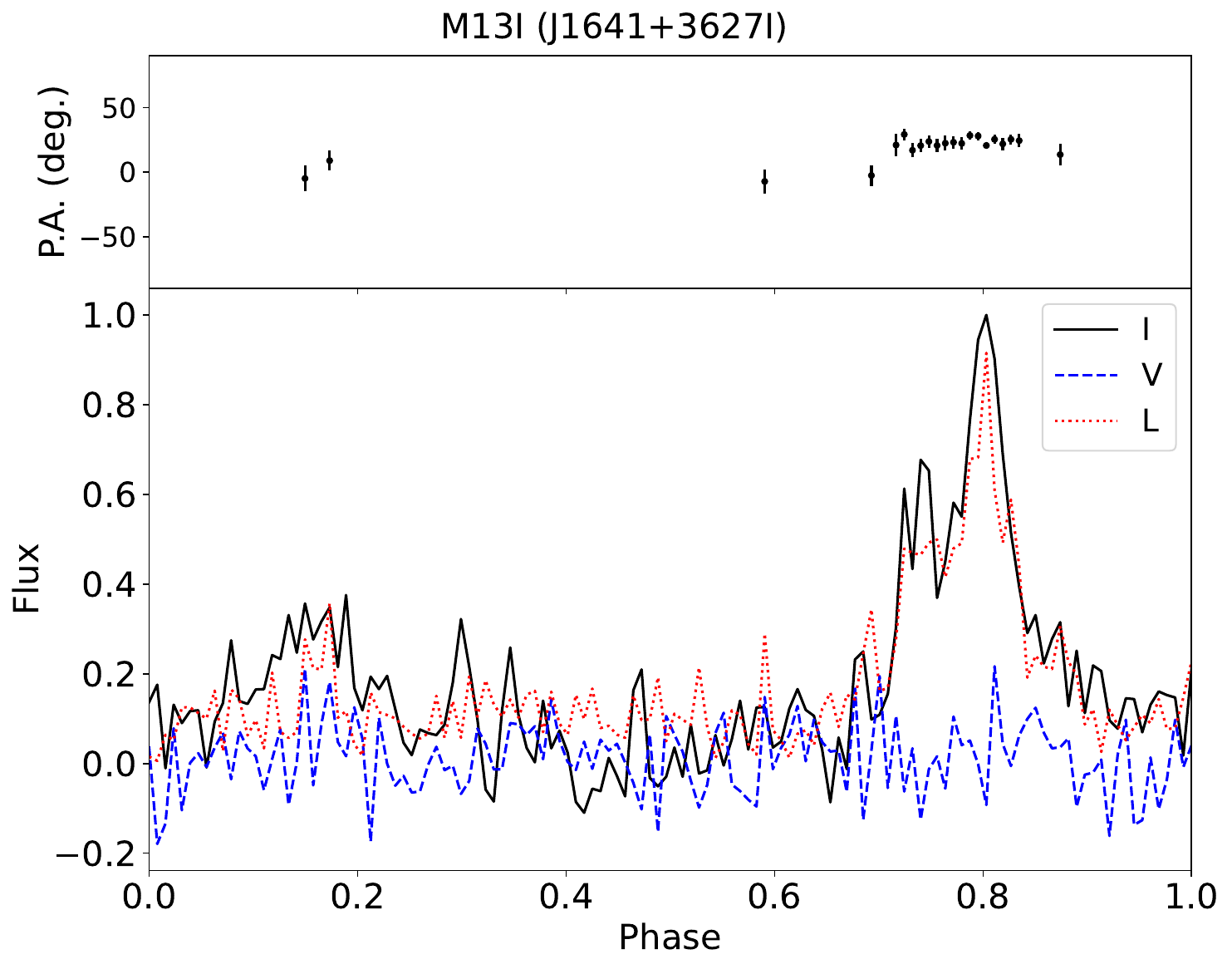}
}
\caption{Polarization profiles of M13A, B, C, D, E, F, G and I. The black (solid), red (dot) and blue (dash) curve represent total intensity, linear polarization and circular polarization, respectively.\label{fig:p}}
\end{figure*}

Several of the M13 pulsars are very faint radio sources, with flux densities at the \(\mu\)Jy level. To investigate their emission properties in detail, we constructed high S/N integrated profiles using data from the brightest few observing epochs. The ephemerides used for folding these profiles were obtained from the timing analysis presented in this work (see Section~\ref{ssec:timing}). Figure~\ref{fig:p} displays the polarization profiles for M13A through M13G (M13H is excluded, as no timing solution has yet been obtained for it). The emission from M13C, M13D, and M13E spans a wide pulse longitude. M13D is an inter-pulse pulsar, exhibiting two distinct radio emission pulses separated by approximately half a rotation phase. We measured the pulse widths at both half-maximum and 10\% of the peak height for these pulsars. Using the radiometer equation \citep{lk04}, we estimated the flux densities for M13A through M13F. Additionally, we computed the fractions of linear polarization (\(L/I\)), circular polarization (\(V/I\)), and absolute circular polarization (\(|V|/I\)). Among these pulsars, M13A through M13C exhibit significant circular polarization, with fractions exceeding 10\%. M13I shows a notably high linear polarization fraction of approximately 77\%. All of these results are summarized in Table~\ref{tab:rm}. 

We measured RMs of these 8 pulsars in M13 using the Bayesian Lomb–Scargle periodogram method developed in \citet{mfc+15,zk09} and adopted for RM determination by \citet{pnt+19}. This approach combines Bayesian statistics with Lomb–Scargle periodograms to search for periodicities in data series. In this framework, the intrinsic Stokes parameters \(Q_{\text{int}}\) and \(U_{\text{int}}\) can be expressed as harmonic functions of the RM:
\begin{equation}
\begin{split}
    &Q_{\text{int}} = I_{\text{int}}p\cos(2\chi)\cos(2\text{RM}
    \lambda^2 + 2\text{PA}_0) \\
    &U_{\text{int}} = I_{\text{int}} p\cos(2\chi)\sin(2\text{RM}
    \lambda^2 + 2\text{PA}_0),
\end{split}
\end{equation}
where $I_{\text{int}}$ is the intrinsic intensity, $p$ is the linear polarization fraction, and PA$_0$ is the initial polarization position angle. We assumed that the observed values $Q_{\text{obs}}$ and $U_{\text{obs}}$, the normalized Stokes parameters $q_{\text{obs}} = Q_{\text{obs}}/I_{\text{obs}}$ and $u_{\text{obs}} = U_{\text{obs}}/I_{\text{obs}}$ as well as their uncertainties $\sigma_q$ and $\sigma_u$ are  normally distributed.
%The observed values $Q_{\text{obs}}$ and $U_{\text{obs}}$ are directly obtained from the data, which we assumed to be normally distributed. The normalized Stokes parameters $q_{\text{obs}} = Q_{\text{obs}}/I_{\text{obs}}$ and $u_{\text{obs}} = U_{\text{obs}}/I_{\text{obs}}$, as well as their uncertainties $\sigma_q$ and $\sigma_u$.
By writing $c_i = \cos(2\text{RM}\lambda_i^2 - \theta)$ and $s_i = \sin(2RM\lambda_i^2 - \theta)$,
the normalized Stokes $q_{\text{obs}}$ and $u_{\text{obs}}$ can be expressed as
\begin{equation}
\begin{aligned}
& q_{\text{obs},i} = Ac_i + Bs_i + \gamma_q + \epsilon_{q,i}, \\
& u_{\text{obs},i} = As_i - Bc_i + \gamma_u + \epsilon_{u,i},
\end{aligned}
\end{equation}
where the oscillation amplitudes $A$, $B$, the offsets $\gamma_q$ and $\gamma_u$, and the phase $\theta$ are nuisance parameters that were later marginalized over. The noise terms $\epsilon_{q,i}$ and $\epsilon_{u,i}$ were assumed to be normally distributed. Thus, a Gaussian likelihood function can be constructed for the normally distributed random variables:
\begin{multline*}
\mathcal{L} = \prod_{i=1}^{N_{ch}} \frac{1}{\sqrt{2\pi \sigma_{q,i} \eta}} \exp \left( -\frac{(q_{obs,i} - Ac_{i} - Bs_{i} - \gamma_q)^2}{2(\sigma_{q,i} \eta)^2} \right) \times \\
\times \prod_{i=1}^{N_{ch}} \frac{1}{\sqrt{2\pi \sigma_{u,i} \eta}} \exp \left( -\frac{(u_{obs,i} + As_{i} - Bc_{i} - \gamma_u)^2}{2(\sigma_{u,i} \eta)^2} \right),
\end{multline*}
where $\eta$ accounts for additional uncertainty in the measured RMs. The Bayes' theorem can be used to obtain the posterior distribution of the model parameters:
\begin{equation}
    p(\mathcal{M}|\mathcal{D}) = 
    \frac{p(\mathcal{M})p(\mathcal{D}|\mathcal{M})}{p(\mathcal{D})}.
\end{equation}
Assuming uniform prior distributions $p(\mathcal{M})$  for the parameters and neglecting the normalization constant, the posterior probability$p(\mathcal{M}|\mathcal{D})$ is directly proportional to the Gaussian likelihood. The resulting posterior was then analytically marginalized over all nuisance parameters (A, B, $\gamma_q$ and $\gamma_u$), so that only dependence on the RM is left.The posterior probability of the RM was recovered via maximum a posteriori (MAP) estimation. The uncertainty in the RM value was determined by the full width at half maximum (FWHM). The measured RMs for each pulsar are listed in Table~\ref{tab:rm}. These values are consistent with those obtained using the \texttt{rmfit} routine in the \textsc{psrchive} package, but with more realistic uncertainty estimates.

%Using the measured RMs and the dispersion measures (DMs) from Table~\ref{tab:timing_solution1}, we calculated the mean LoS magnetic field strength (\(B_{||}\)) at the location of M13A through M13G. These results are also presented in Table~\ref{tab:rm}. The derived \(B_{||}\) values are generally consistent across pulsars, with only modest variations (see Section~\ref{ssec:rm} for more discussions).

\begin{table*}
\centering
\caption{Properties of the average pulse profiles shown in Figure~\ref{fig:p}. $B_{\parallel}$ is the LoS magnetic field strength derived from RM and DM. $S$ is the mean flux density. $L/I$, $|V|/I$, and $V/I$ are the fractional linear, absolute circular, and circular polarizations, respectively. $W_{50}$ and $W_{10}$ are the pulse widths at 50\% and 10\% of the peak intensity, respectively. The flux densities for M13G and M13I are taken from \citet{ywz+25} and \citet{lwq+25}, respectively. }
\label{tab:rm}
\begin{tabular}{lllllllllll}
\hline\hline
PSR      & A  & B  & C  & D      & E & F &G &I\\ 
\hline
RM ($\text{rad}\cdot\text{m}^{-2}$)  & 11.9(8)  & 16.2(8)  & 14(2)   & 14(1) & 17(2)  & 9(6)& 17(9) & 17(4)\\
DM (pc cm$^{-3}$)& 30.43850(8) & 29.4468(5) & 30.1290(10) & 30.4494(2)&  30.5386(5)      & 30.368(1)       & 30.757(3) & 29.58(2)\\
$B_{\parallel}$ ($\mu$G) & 0.44 & 0.68 & 0.57 & 0.42 & 0.69 & 0.37 & 0.68 & 0.71 \\
S (mJy) &0.18 & 0.01 & 0.03&0.02 &0.003 & 0.005 &0.0024 &0.0018\\
L/I(\%) & 21(4) & 26(7) & 39(7) & 17(4) & 34(5) & 16(2) & 15(2) & 77(8)\\
$\lvert V \rvert$/I(\%) & 26(7) & 17(6) & 12(3) & 1.7(4) & 1.2(5) & 8(1) & 5(1)& 5(3)\\
V/I(\%) & -25.3(8)& 17.4(8) & -10.1(4) & 1.9(2) & -1.4(6) & -1(2) &$-$3(2) & 2(4)\\
W$_{50}$ ($^\circ$) & 39(3) & 17(3) & 14(3) & 14(3)& 14(3)& 37(3) & 23(3) & 37(3)\\
W$_{10}$ ($^\circ$) & 51(3) & 87(3) & 51(3) & 39(3) & 28(3) & 239(3)& --& -- \\
\hline
\end{tabular} 
\end{table*}

\subsection{Timing analysis} \label{ssec:timing}

We performed timing analysis starting with the timing solutions reported in \citet{wps+20}, \citet{ywz+25}, and \citet{lwq+25}. For each pulsar, we refitted the timing solution using the new sets of TOAs. In the timing fits, we adopted TCB units, the Jet Propulsion Laboratory's DE440 Solar System ephemeris \citep{pfwb21}, and the TT(BIPM2023) time standard \citep{pet09}\footnote{\protect\url{https://www.bipm.org/en/time-ftp/tt-bipm-}}. For each pulsar, we examined the inclusion of additional timing parameters beyond the previous models, such as proper motions and post-Keplerian (PK) parameters, and generally retained only those measured with a significance greater than 2--3$\sigma$. We then performed a Bayesian timing and noise analysis to refine the timing-model parameter estimates, using the \temponest{} software package \citep{lah+14}. White noise in the data was modeled with two parameters: a multiplicative factor ($E_{\rm f}$) to account for possible misestimation of TOA uncertainties, and an additive term ($E_{\rm q}$) added in quadrature to incorporate other noise contributions, such as pulse phase jitter and systematics \citep[e.g.,][]{lvk+11}. These parameters alter the TOA uncertainty ($\sigma^2_{\rm r}$) as follows:
\begin{equation}
    \sigma^2 = E^2_{\rm q} + E^2_{\rm f}\,\sigma^2_{\rm r}.
    \label{eq:whitenoise}
\end{equation}
We also searched for potential red noise in the data, considering chromatic red noise arising from dispersion measure (DM) variations and achromatic red noise, and did not find significant evidence for their presence. 

\begin{figure*}
\centering
\includegraphics[width=\textwidth, angle=0, scale=1.0]{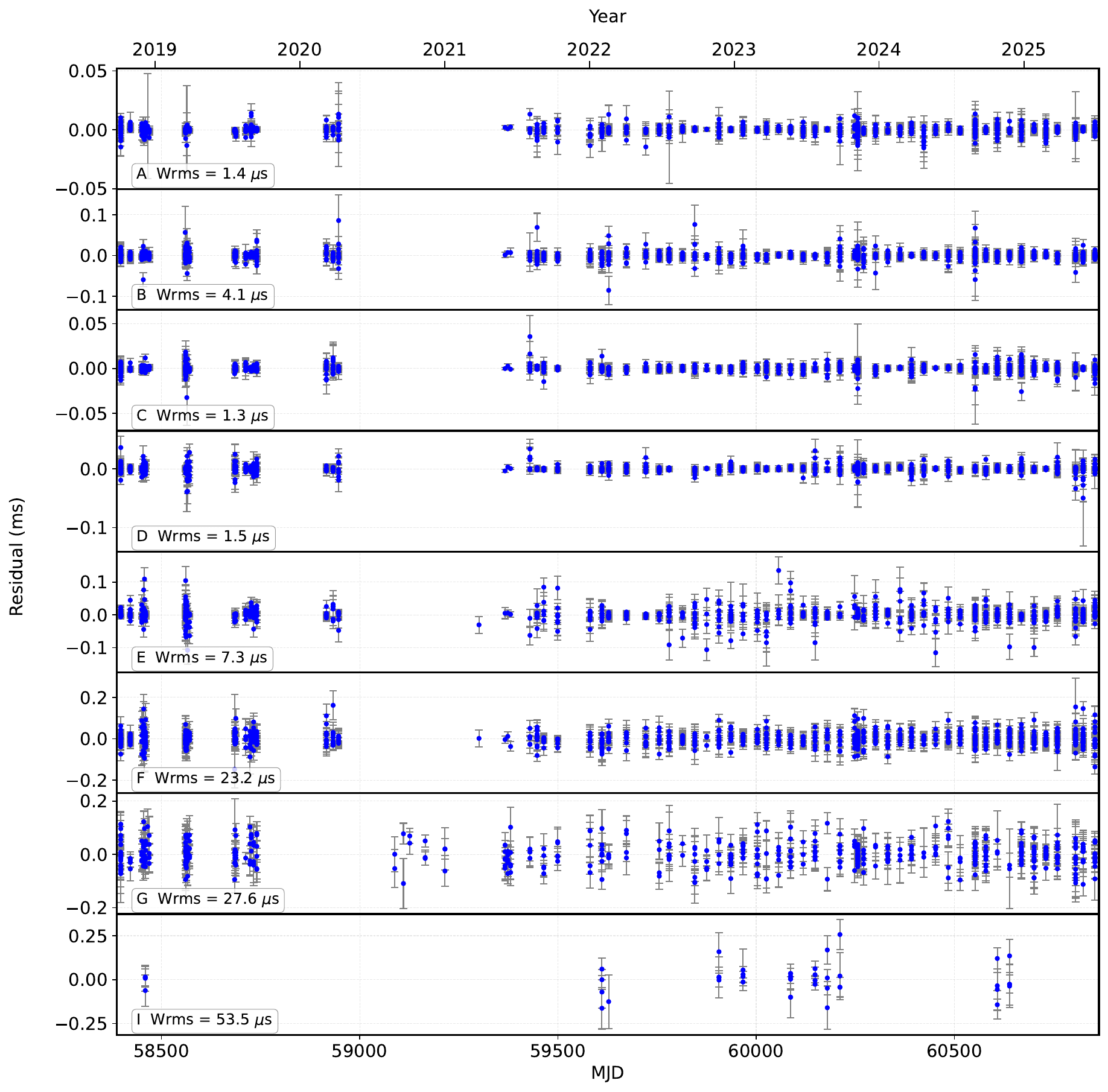}
\caption{Timing residuals as a function of time for M13 pulsars (except for M13H), obtained with the timing solutions presented in Tables~\ref{tab:timing_solution1} and \ref{tab:timing_solution2}. }
\label{fig:resi}
\end{figure*}

The results of the Bayesian timing analysis are presented in Tables~\ref{tab:timing_solution1} and~\ref{tab:timing_solution2}, and timing residuals are displayed in Figure~\ref{fig:resi}. Compared to the timing solutions reported in \citet{wps+20}, \citet{ywz+25}, and \citet{lwq+25}, our results show broad improvements, including increased measurement precision of parameters, detection of new parameters and application of more suitable timing models. All pulsars yield measurement of derivative of spin frequency with high precision. The values of M13A, D and G are positive, suggesting that they are dominated by the gravitational potential of the cluster (see Section~\ref{ssec:potential} for more details). Some of the pulsars yields marginal evidence of the presence of second spin frequency derivative, which may also be an impact of the cluster potential. However, this needs to be verified by future studies. For all pulsars except M13I, proper motions are now well measured. Combined with the cluster distance, these measurements enable the derivation of transverse velocities for the pulsars and provide a means to probe the cluster's gravitational potential (see Sections~\ref{ssec:pm} and~\ref{ssec:potential}).

%For M13D, though the orbital eccentricity is only $5.7\times10^{-4}$, it can now be measured with high significance, which allows us to employ the \texttt{DD} timing model for timing analysis. We detected significant Shapiro delay signiture in the data, which is charaterized with the sine of orbital inclination angle ($\sin{i}$) and mass of the companion ($M_{\rm 2}$). We also detected significant secular variation in the longitude of periastron ($\dot{\omega}$), orbital period ($\dot{P}_{\rm b}$) and projected semi-major axis ($\dot{x}$). The Shapiro-delay and periastron advance can be constrain the masses of the two pulsars (see Section~\ref{ssec:mass}). The variation in orbital period can be used to explore the potential of the cluster, together with the measurements of derivative of spin frequency (see Section~\ref{sec:potential}). 

For M13D, although the orbital eccentricity is only $5.7\times10^{-4}$, it is now measured with high significance, allowing us to employ the \texttt{DD} timing model for our timing analysis. We also saw strong evidence for the detection of some post-Keplerian parameters, which will be studied in more detail in a subsequent work. M13E is a black-widow pulsar that exhibits clear orbital eclipsing \citep{wps+20}. Our new timing analysis has enabled the measurement of orbital frequency derivatives up to the seventh order. This suggests an active magnetic field and a time-varying gravitational quadrupole moment of the companion star, similar to what has been observed in many other black-widow pulsars \citep[e.g.,][]{prf+14}. M13G has a spin period of 4.32\,ms, an orbital period of 0.12\,days, and a median companion mass of 0.01\,M$_{\odot}$. These properties suggest that M13G is possibly 
%\sout{is also}
a black widow pulsar, a subclass of binary pulsars typically characterized by a companion mass of less than $0.1\,M_{\odot}$ and an orbital period shorter than one day \citep{kl25}. Interestingly, our timing analysis does not reveal any significant orbital variations for this pulsar, nor is there clear evidence of orbital eclipsing in the profile data, although we cannot exclude the possibility that the absence of eclipsing is due to its low flux density. It is therefore possible that M13G belongs to the subclass of black-widow pulsars that exhibit relatively stable timing behavior \citep{bjs+20}. For M13I, our analysis did not detect a significant second derivative of the spin frequency ($\ddot{\nu}$), in contrast to the findings of \citet{lwq+25}. Instead, we obtained a 2$\sigma$ upper limit of 1.1$\times10^{-24}$s$^{-3}$. This is more consistent with the $\ddot{\nu}$ values constrained for other M13 pulsars, which typically range from $10^{-26}$--$10^{-28}$.

%\begin{figure*}
%\centering
%\includegraphics[width=\textwidth, angle=0]{img/M13overlay_chandra.pdf}
%\caption{09876}
%\label{fig:overlay}
%\end{figure*}

% more precious Ra, Dec ?
% proper motion Ra and Dec ?
% F2 ?
% Post-Keplerian paramters and Mp and Mc mass.

\begin{table*}[!htbp]
\centering
\caption{Measured and derived timing-model parameters of M13 pulsars. Here the values are the medians of the posterior distributions from the Bayesian timing analysis. The brackets represent the 1-$\sigma$ credible interval of the respective parameters. The proper motion terms are defined as: $\mu_\alpha = \dot{\alpha}\cos\delta$, $\mu_\delta=\dot{\delta}$. \label{tab:timing_solution1}}
\hspace*{-1.8cm}
\begin{tabular}[c]{lllll}
\hline
%\multicolumn{5}{l}{\rule{17.7cm}{0.5pt}} \\
Pulsar & M13A & M13B & M13C & M13D \\
\hline
%\multicolumn{5}{l}{\rule{17.7cm}{0.5pt}} \\
MJD range & 58397--60854 & 58397--60854 & 58397--60854   & 58397--60854 \\
Number of TOAs & 969 & 991 & 986  & 958 \\
rms timing residuals ($\mu$s) & 1.31 & 4.08    & 1.26    & 1.42 \\
Reference epoch (MJD) & 59455 & 58562  & 58397       & 58397  \\
\hline
\multicolumn{5}{c}{Measured parameters} \\
\hline
Right Ascension, $\alpha$ (J2000) & 16:41:40.869318(2) & 16:41:40.39146(1)        & 16:41:41.007635(5)        & 16:41:42.395403(6) \\
Declination, $\delta$ (J2000) & 36:27:14.97136(5)      & 36:25:58.4902(3)         & 36:27:2.7459(1)           & 36:27:28.2023(2)   \\
Spin frequency, $\nu$ (Hz) & 96.3622331423575(6)       & 283.440943183802(8)      & 268.666866195544(5)       & 320.688695691377(6) \\
Derivative of spin frequency, $\dot{\nu}$ (s$^{-2}$)   & 7.1851(6)$\times10^{-17}$ & -2.184(5)$\times10^{-17}$ & -1.1393(6)$\times10^{-16}$ & 2.39735(10)$\times10^{-15}$ \\
Second derivative of spin frequency, $\ddot{\nu}$ (s$^{-3}$) & -4(2)$\times10^{-28}$ & --- & -1.4(5)$\times10^{-27}$ & 2.4(8)$\times10^{-27}$ \\
DM (cm$^{-3}$~pc) & 30.43850(8) & 29.4468(5) & 30.1290(10) & 30.4494(2) \\
DM1 (cm$^{-3}$~pc~yr$^{-1}$) & 0.00068(3) & 0.0006(1)      & -0.0010(2)      & 0.00070(4) \\
DM2 (cm$^{-3}$~pc~yr$^{-2}$) & --- & ---      & 0.00023(4) & --- \\
Proper motion in $\alpha$, $\mu_{\rm\alpha}$ (mas\,yr$^{-1}$) & -2.95(1)    & -3.31(4)    & -3.36(1) & -3.00(2) \\
Proper motion in $\delta$, $\mu_{\rm\delta}$ (mas\,yr$^{-1}$) & -2.81(2)    & -2.32(6)    & -2.38(2) & -2.50(3) \\
Binary model & --- & ELL1 & --- & DD \\
Orbital period, $P_{\rm b}$ (d) & --- & 1.25911263051(5) & --- & 0.59144286(3) \\
Projected semi-major axis, $x$ (s) & --- & 1.3885455(2) & --- & 0.9243146(4) \\
Longitude of periastron, $\omega$ (deg) & --- & --- & --- & 15.12(5) \\
Epoch of periastron (MJD), $T_{\rm 0}$ & --- & --- & --- & 58397.40914(8) \\
Orbital eccentricity, $e$ & --- & --- & --- & 0.0005688(2) \\
Epoch of ascending node (MJD), $T_{\rm asc}$ & --- & 58561.78060931(6) & --- & --- \\
$\hat{x}$ component of the eccentricity, $\kappa$ & --- & 2(3)$\times10^{-7}$ & --- & --- \\
$\hat{y}$ component of the eccentricity, $\eta$ & --- & -1.6(4)$\times10^{-6}$ & --- & --- \\
%Advance of periastron, $\dot{\omega}$ (deg/yr) & --- & ---  & --- & 0.736(10) \\
%Orbital period derivative, $\dot{P}_{\rm b}$ & --- & --- & --- & -4.3(2)$\times10^{-13}$ \\
%Derivative of $x$, $\dot{x}$ & --- & --- & --- & 4.4(1.4)$\times10^{-15}$ \\
%Sine of inclination angle, $\sin{i}$ & --- & --- & --- & 0.9986(8) \\
%Companion mass, $M_{\rm c}$ ($M_{\odot}$) & --- & --- & --- & 0.25(2) \\
\hline
\multicolumn{5}{c}{Derived parameters} \\
\hline
Spin period, $P$ (ms) & 10.3775096050619(1) & 3.5280718048963(1) & 3.72208160299220(7) & 3.11828889959494(6) \\
Spin period derivative, ($\dot{P}$) & $-7.742(2)\times10^{-21}$ & $2.719(7)\times10^{-22}$  & $1.5783(9)\times10^{-21}$ & $-2.3311(1)\times10^{-20}$ \\
Mass function, $f(M_{\rm p})$ (${ M}_\odot$) & --- & 0.001813151(1) & --- & 0.002423911(3) \\
Orbital eccentricity, $e$ & --- & $1.6(4)\times10^{-6}$ & --- & --- \\
%Total mass, $M_{\rm tot}$ ($M_{\odot}$) & --- & --- & --- & --- \\
Min. companion mass, $M_{\rm c, min}$ ($M_{\odot}$) & --- & 0.1605 & --- & 0.1782 \\
Median companion mass, $M_{\rm c, med}$ ($M_{\odot}$) & --- & 0.1876 & --- & 0.2085 \\
Max. companion mass, $M_{\rm c, max}$ ($M_{\odot}$) & --- & 0.4074 & --- & 0.4572 \\
Position offset, $\theta_{\perp}$ (arsec) & 21.9 & 98.4 & 33.5 & 18.3\\
Shklovskii effect, $\mu^{2}D/c$ ($s^{-1}$) & $2.99(2)\times10^{-19}$ & $2.94(7)\times10^{-19}$ & $3.05(2)\times10^{-19}$ & $2.75(4)\times10^{-19}$\\
\hline
\end{tabular}
\end{table*}

\begin{table*}[!htbp]
\centering
\caption{Continuation of Table~\ref{tab:timing_solution1}. \label{tab:timing_solution2}}
\hspace*{-1.8cm}
\begin{tabular}[c]{lllll}
\hline
%\multicolumn{5}{l}{\rule{17.7cm}{0.5pt}} \\
Pulsar & M13E & M13F & M13G & M13I \\
\hline
%\multicolumn{5}{l}{\rule{17.7cm}{0.5pt}} \\
MJD range & 58397--60854                 & 58397--60854     & 58397--60854   & 58459--60639 \\
Number of TOAs & 839                     & 926              & 542           & 45 \\
rms timing residuals ($\mu$s) & 7.30     & 23.23            & 27.6    & 53.5 \\
Reference epoch (MJD) & 58397            & 58398            & 60256       & 60221  \\
\hline
\multicolumn{5}{c}{Measured parameters} \\
\hline
Right Ascension, $\alpha$ (J2000) & 16:41:42.02222(3) & 16:41:44.60629(8)      & 16:41:42.95306(8)       & 16:41:42.018(2) \\
Declination, $\delta$ (J2000) & 36:27:34.9719(5)      & 36:28:16.006(2)         & 36:29:21.704(1)           & 36:27:36.61(3)   \\
Spin frequency, $\nu$ (Hz) & 402.09370234157(2)       & 332.94480495068(4)      & 231.29058842033(1)       & 156.8583827858(2) \\
Derivative of spin frequency, $\dot{\nu}$ (s$^{-2}$)  & -2.8700(1)$\times10^{-15}$      & -1.6413(3)$\times10^{-15}$     & 3.498(7)$\times10^{-16}$ & -5.5794(6)$\times10^{-14}$ \\
Second derivative of spin frequency, $\ddot{\nu}$ (s$^{-3}$) & --- & --- & -6(1)$\times10^{-26}$      & --- \\
DM (cm$^{-3}$~pc) & 30.5386(5)      & 30.368(1)       & 30.757(3) & 29.58(2) \\
DM1 (cm$^{-3}$~pc~yr$^{-1}$) & --- & 0.0006(1)      & ---      & --- \\
Proper motion in $\alpha$, $\mu_{\rm\alpha}$ (mas\,yr$^{-1}$) & -3.30(8)    & -3.4(2)    & -2.5(4) & --- \\
Proper motion in $\delta$, $\mu_{\rm\delta}$ (mas\,yr$^{-1}$) & -2.7(1)     & -2.4(4)    & -2.1(6) & --- \\
Binary model & ELL1 & ELL1  & ELL1 & DD \\
Orbital period, $P_{\rm b}$ (d) & --- & 1.3780051257(3) & 0.1205237211(4) & 18.2337773(2) \\
Projected semi-major axis, $x$ (s) & 0.0358747(4) & 1.251700(1) & 0.016787(2) & 20.71500(4)\\
Longitude of periastron, $\omega$ (deg) & --- & --- & --- & 251.059(7) \\
Epoch of periastron (MJD), $T_{\rm 0}$ & --- & --- & --- & 59972.6193(4)\\
Orbital eccentricity, $e$ & --- & --- & --- & 0.064335(9) \\
Epoch of ascending node (MJD), $T_{\rm asc}$ & 58397.2762180(5) & 58398.0011775(4) & 60256.359913(2) & --- \\
$\hat{x}$ component of the eccentricity, $\kappa$ & 0.00031(2) & 4(2)$\times10^{-6}$ & 0.0002(2) & --- \\
$\hat{y}$ component of the eccentricity, $\eta$ & -8(2)$\times10^{-5}$ & 4(2)$\times10^{-6}$ & -0.0003(2) & --- \\
Orbital frequency, FB0 (s$^{-1}$) & 0.000102773357(2) & --- & --- & --- \\
First derivative of orbital frequency (s$^{-2}$) & 8(4)$\times10^{-19}$ & --- & --- & --- \\
Second derivative of orbital frequency (s$^{-3}$) & -2.1(4)$\times10^{-25}$ & --- & --- & --- \\
Third derivative of orbital frequency (s$^{-4}$) & 2.3(3)$\times10^{-32}$ & --- & --- & --- \\
Fourth derivative of orbital frequency (s$^{-5}$) & -1.4(1)$\times10^{-39}$ & --- & --- & --- \\
Fifth derivative of orbital frequency (s$^{-6}$) & 5.4(5)$\times10^{-47}$ & --- & --- & --- \\
Sixth derivative of orbital frequency (s$^{-7}$) & -1.2(1)$\times10^{-54}$ & --- & --- & --- \\
Seventh derivative of orbital frequency (s$^{-8}$) & 1.16(10)$\times10^{-62}$ & --- & --- & --- \\
\hline
\multicolumn{5}{c}{Derived parameters} \\
\hline
Spin period, $P$ (ms) & 2.4869824973049(1) & 3.0035008359663(4)          & 4.3235654629521(2)     & 6.375177292025(7)  \\
Spin period derivative, ($\dot{P}$) & $1.77514(8)\times10^{-20}$  & $1.4806(3)\times10^{-20}$       & $-6.54(1)\times10^{-21}$     & $2.2676(2)\times10^{-18}$ \\
Mass function, $f(M_{\rm p})$ (${ M}_\odot$) & 0.0000039087(1) & 0.001108874(4)  & 0.0000003496(1)  & 0.0287068(1) \\
Orbital eccentricity, $e$ & 0.00032(2)         & $6(2)\times10^{-6}$ & 0.00035(22) & --- \\
Min. companion mass, $M_{\rm c, min}$ ($M_{\odot}$) & 0.0194 & 0.1347 & 0.0086 & 0.4537 \\
Median companion mass, $M_{\rm c, med}$ ($M_{\odot}$) & 0.0225 & 0.1571  & 0.0100 & 0.5406 \\
Max. companion mass, $M_{\rm c, max}$ ($M_{\odot}$) & 0.0451 & 0.3364 & 0.0199 & 1.3681 \\
Position offset, $\theta_{\perp}$ (arsec) & 11.2 & 64.0 & 108.3 & 11.1\\
Shklovskii effect, $\mu^{2}D/c$ ($s^{-1}$) & $3.3(10)\times10^{-19}$ & $3.1(4)\times10^{-19}$ & $1.9(6)\times10^{-19}$ & ---\\
\hline
\end{tabular}
\end{table*}

\subsection{Scintillation analysis} \label{ssec:scin}
\subsubsection{Dynamic spectrum} \label{sssec:ds}

\begin{figure*}[!ht]
\center
 \includegraphics[width=16 cm, angle=0]{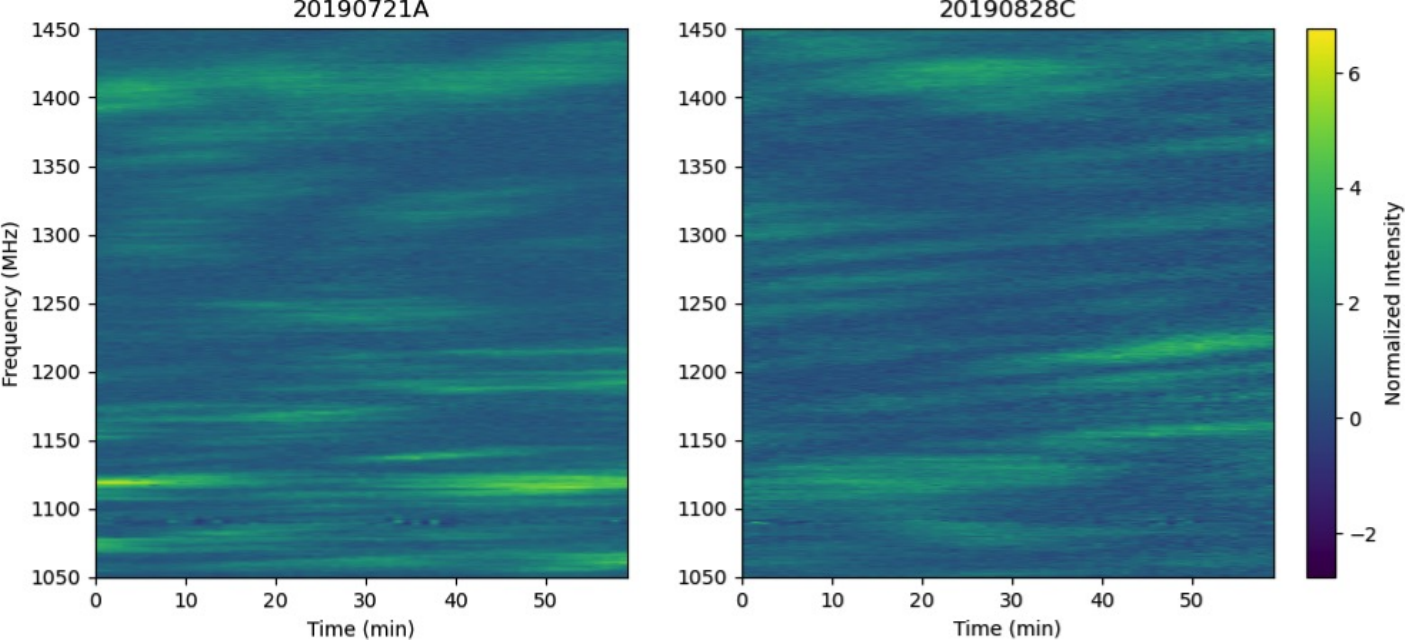}
  \includegraphics[width=16 cm, angle=0]{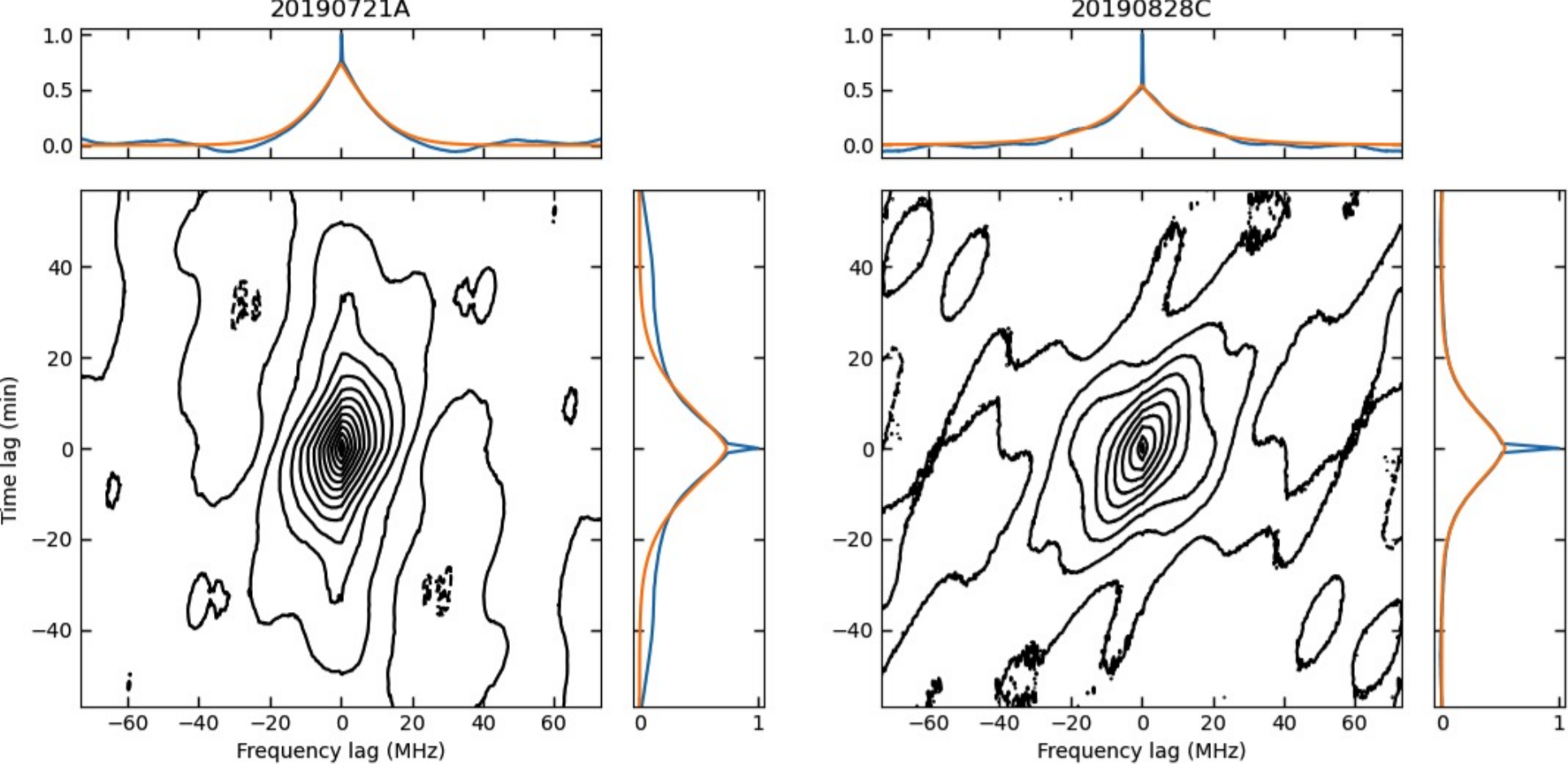}
    \caption{Top raw: The dynamic spectra of M13A (left) and M13C (right) at 1250\,MHz, respectively. Bottom raw: The ACFs of M13A (left) and M13C (right) at 1250\,MHz, respectively. The orange curves indicate the best-fit results to the one-dimensional frequency-domain and time-domain ACFs, which were used to derive the scintillation bandwidth, scintillation timescale and drift rate, respectively. \label{fig:ds}}
\end{figure*}

Study of interstellar scintillation of GC pulsars probes the small‑scale structure, turbulence, and magnetic fields of the ISM within the cluster, and helps locate scattering screens distant from the Galactic plane. Such investigations are typically carried out using dynamic and secondary spectra. From the dynamic spectra of M13A and M13C, scintillation patches can be identified in a small subset of the observations. A few of these examples are shown in Figure~\ref{fig:ds}. To estimate the scintillation timescale ($\Delta t_{d}$), decorrelation bandwidth ($\Delta \nu_{d}$) and drift rate of the intensity pattern ($dt/d\nu$), we computed the autocorrelation function (ACF) of the dynamic spectra for both pulsars. Following the method described in \cite{2025SCPMA..6839512W}, we fitted the one-dimensional time-domain ACF using the following equation to derive $\Delta \tau_{d}$:
\begin{equation}
\rho(0, \Delta t) = A e^{-\left|\frac{\Delta t}{\Delta t_d}\right|^{\alpha_0}} \left(1 - \frac{|\Delta t|}{T}\right),
\label{eq:acf_time}
\end{equation}
where $A$ is the ACF amplitude which was also fitted simultaneously. Similarly, $\Delta \nu_d$ and $dt/d\nu$ were obtained by fitting the one-dimensional frequency-domain ACF with the following equation:
\begin{equation}
\rho(\Delta \nu, 0) = A e^{-\left(\left|\frac{0 - \frac{dt}{d\nu}\Delta\nu}{\Delta t_d}\right|^{\frac{3\alpha_0}{2}} + \left|\frac{\Delta\nu}{\Delta\nu_d /ln2}\right|^{\frac{3}{2}}\right)^{\frac{2}{3}}} \left(1 - \frac{|\Delta\nu|}{F}\right),
\label{eq:acf_freq}
\end{equation}
where the value of $A$ obtained from the time-domain fit was fixed as a constant. In Equation~\ref{eq:acf_time}, $\rho(0,0) = A + w = 1$, where $A$ and $w$ are smoothing parameters for the white-noise peak at (0,0). The exponent $\alpha_0 = 5/3$ corresponds to Kolmogorov turbulence, and the factor $1 - |\Delta t|/T$ corrects for the finite observation length $T$. In Equation~(\ref{eq:acf_freq}), the term $1 - |\Delta\nu|/F$ accounts for the finite bandwidth $F$. Further details can be found in \citet{yzw+2026}. 

Figure~\ref{fig:ds} shows the ACFs corresponding to the dynamic spectra, with the best-fitting results of the one-dimensional time-domain and frequency-domain ACFs overlaid as orange lines. The derived values of $\Delta t_{d}$, $\Delta \nu_{d}$, and $dt/d\nu$ for M13A and C are listed in Table~\ref{tab:acf_r}, based on 13 and 6 observations, respectively. Since the observing durations for these pulsars are relatively short compared with the scintillation timescales, we excluded from Table~\ref{tab:acf_r} measurements where $\Delta t_{d}$ was comparable to or exceeded the observation length, as well as those with fractional uncertainties in $\Delta t_{d}$ larger than 20\%. Furthermore, because the sign of $dt/d\nu$ cannot be determined from the one-dimensional frequency-domain ACF fitting, we report only its absolute value.

As listed in Table~\ref{tab:acf_r}, M13A exhibits a scintillation timescale $\Delta t_{d}$ of 15--45~min and a scintillation bandwidth $\Delta \nu_{d}$ of 7--17\,MHz, with a mean value of $12.9 \pm 4.4$\,MHz. M13C shows $\Delta t_{d}$ of 13--30\,min and $\Delta \nu_{d}$ of 6--13\,MHz, averaging $9.3 \pm 3.0$\,MHz. The scintillation timescales show considerably larger variations than the scintillation bandwidths. This can be attributed to two main factors: (1). the relatively short observing duration compared with $\Delta t_{d}$, which may result in less accurate measurements; (2). underestimated uncertainties and possible variations in the scattering screen velocity. The mean $\Delta \nu_{d}$ values of M13A and C are mutually consistent within 1~$\sigma$, suggesting that they share a common scattering screen. The corresponding scintillation strengths, $u = \sqrt{\nu / \Delta \nu_{d}}$ \citep{1990ARA&A..28..561R}, are 9.8 and 11.6, respectively, confirming that both pulsars are in the strong scintillation regime.

\begin{table*}
\caption{Values and uncertainties of $\Delta t_d$, $\Delta\nu_d$ and $\left|dt/d \nu\right|$ for M13A and C.}
\centering
\setlength\tabcolsep{3.0pt}
\footnotesize
\begin{tabular}{cccccc}
\hline
UTC & T (min) &$\Delta t_d$ (min) & $\Delta\nu_d$ (MHz) & $\left|dt/d \nu\right|$ (min/MHz) \\
\hline 
& & A&& \\
\hline
2018/10/06 &227& 16.62$\pm$1.93 & 16.50$\pm$10.55 & 0.93$\pm$0.30 \\
2018/11/28 &60& 15.76$\pm$2.96 & 18.83$\pm$3.83 & 0.0 \\
2019/07/20 &60& 18.57$\pm$3.87 & 18.89$\pm$4.84 & 1.36$\pm$0.03 \\
2019/07/21 &60& 16.87$\pm$2.84 & 14.15$\pm$4.43 & 1.34$\pm$0.11 \\
2019/09/06 &60& 24.58$\pm$4.89 & 16.75$\pm$3.91 & 1.05$\pm$0.04 \\
2020/03/08 &258& 14.63$\pm$2.47 & 12.13$\pm$5.35 & 1.32$\pm$0.16 \\
2020/03/25 &60& 19.90$\pm$3.80 & 15.73$\pm$2.92 & 0.31$\pm$0.06 \\
2022/02/18 &67& 31.67$\pm$4.71 & 7.67$\pm$3.14 & 2.12$\pm$0.90 \\
2022/08/23 &90& 43.34$\pm$7.06 & 8.81$\pm$1.94 & 0.0 \\
2023/03/23 &90& 41.48$\pm$5.76 & 7.82$\pm$1.98 & 0.0\\
2023/09/24 &69& 29.26$\pm$4.45 & 9.87$\pm$5.51 & 1.96$\pm$0.83 \\
2025/01/26 &146& 45.45$\pm$6.90 & 14.24$\pm$3.54 & 2.10$\pm$0.20 \\
2025/05/10 &241& 45.23$\pm$3.86 & 6.79$\pm$2.35 & 1.17$\pm$5.10 \\
\hline 
& & C & &  \\ 
\hline
2018/10/30 &170 & 14.17$\pm$1.22 & 6.91$\pm$6.63 & $1.20\pm$1.39 \\
2018/12/07 &60& 26.21$\pm$4.95 & 13.19$\pm$9.50 & $1.51\pm$0.69 \\
2019/03/21 &60& 17.40$\pm$1.74 & 5.63$\pm$2.73 & 0.0 \\
2019/08/28 &60& 13.29$\pm$1.40 & 8.74$\pm$1.52 & 0.0 \\
2019/08/31 &60& 29.89$\pm$5.60 & 12.13$\pm$5.65 & $1.53\pm$0.50 \\
2022/05/23 &67& 30.15$\pm$4.78 & 9.35$\pm$15.47 & $5.41\pm$1.68 \\
\hline 
%& & D & &  \\
%\hline
%2018/10/30 &170& 46.67$\pm$7.80 & 15.88$\pm$3.93 & 0.0 \\
%2018/12/05 &60& 17.08$\pm$2.41 & 12.32$\pm$5.58 & 0.0\\
%\hline
\end{tabular}
\label{tab:acf_r}
\end{table*}

\subsubsection{Secondary spectrum}\label{sssec:SS}

\begin{figure*}
\center
\includegraphics[width=19 cm, angle=0]{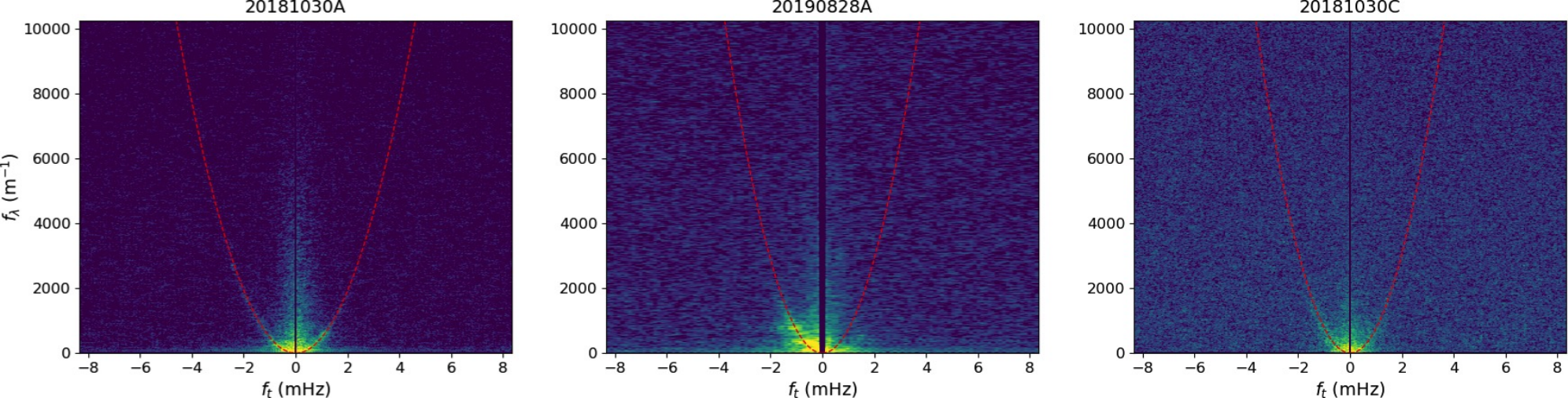}
\caption{The secondary spectra of M13 A and C. The red lines indicate the best-fit arc curvatures. Left and middle panels: secondary spectra of M13A. Right panels: secondary spectra of M13C.}
\label{fig:ss}
\end{figure*}

For observations of M13A and M13C that exhibit clear scintillation patches, we computed their secondary spectra and detected scintillation arcs in a subset of them. A few examples are shown in Figure~\ref{fig:ss}. For M13A, the arcs display two distinct morphologies: one with relatively symmetric power on both sides of the arc, and another with a much stronger left side and a significantly weaker right side. Following \cite{2021NatAs...5..788Y}, we describe the arcs using,
\begin{equation}
f_\lambda=\eta f^2_t+\gamma f_t
\label{equ:arc}
\end{equation}
where $\eta$ is the arc curvature, and $\gamma$ is the gradient parameter. For secondary spectra obtained with equal-wavelength sampling, the parameters in Equation~(\ref{equ:arc}) are given by:
\begin{equation}
\eta=3.086\times10^7\frac{D_{\rm kpc}s(1-s)}{2V^2_{\rm eff, \parallel}}, 
\label{eq:eta_D}
\end{equation}
\begin{equation}
\gamma=3.086\times10^{13}\frac{D_{\rm kpc}(1-s)\theta_g}{\lambda_cV_{\rm eff, \parallel}}.
\label{eq:gamma_D}
\end{equation}
Here, $\eta$ is in units of m$^{-1}$~mHz$^{-2}$, $\gamma$ is in m$^{-1}$~mHz$^{-1}$, $\lambda_c$ is the wavelength corresponding to the central observing frequency in meters, $D$ is the pulsar distance in kpc, $s$ is the fractional screen distance, and $\theta_g$ is the refractive angle in radians. The effective velocity component parallel to the anisotropy axis, $V_{\rm eff,\parallel}$ (in km s$^{-1}$), under the assumption of isotropic scattering, is given by:
\begin{equation}
V_{\rm eff,\parallel} = \left|(1-s) \vec{V}_{\rm pulsar,\perp}  + s \vec{V}_{{\rm Earth, \perp}} - \vec{V}_{\rm scr, \perp}\right|.
\label{eq:V_I}  
\end{equation}
where $\vec{V}_{\rm pulsar,\perp}$ is the pulsar transverse velocity that can be obtained from proper motion measurements, $\vec{V}_{{\rm Earth}}$ is the component of the Earth’s velocity perpendicular to the LoS toward the pulsar, and $\vec{V}_{\rm scr, \perp}$ is the velocity component of the scattering screen perpendicular to the LoS.

To estimate $\eta$ and $\gamma$, we followed the procedures described in \cite{yky+26} to analyze the secondary spectra. First, we transformed the spectra using arc curvatures $\eta_0$ of 400, such that the scintillation arcs appear as vertical features in the normalized secondary spectra. Second, we averaged the power along $f_{\lambda}$ to obtain the power distribution as a function of the normalized Doppler frequency, $f_{\rm t, n}$. Third, we fitted the arc region with a parabolic function to derive the parameters $\beta_N$ and $\beta_P$. Fourth, using $\eta_0$ together with the measured $\beta_N$ and $\beta_P$, we determined $\eta$ and $\gamma$ following the procedure detailed in \cite{yky+26}). As summarized in Table~\ref{tab:arc_curvature}, arc curvatures were measured 12 times for M13A and once for M13C.

In total, five observations of M13A exhibit highly asymmetric arcs, with a strong left arc and a very weak right counterpart. For these observations, only $\beta_N$ could be measured reliably, while $\beta_P$ remained unconstrained. We therefore assumed $\beta_P = \beta_N$ to estimate $\eta$ in these five cases. From Table~\ref{tab:arc_curvature}, we found that the $\eta$ values derived from the seven observations with relatively symmetric arcs are smaller by about 100--300\,m$^{-1}$~mHz$^{-2}$ than those derived from the five observations with highly asymmetric arcs. The observations from 2019/03/19, 2020/03/08, and 2020/03/25 indicate that the corresponding right arcs have larger $\beta_P$ values, suggesting that assuming $\beta_P = \beta_N$ likely overestimates $\eta$. We therefore restricted our analysis of the scattering screen location to the seven observations with symmetric arcs. 

From Table~\ref{tab:arc_curvature}, the $\eta$ values for the seven observations range from 430 to 570\,m$^{-1}$~mHz$^{-2}$. To test whether these variations are due to the Earth's annual motion, we plotted $\eta$ against day of year and compared it with the variation of $\vec{V}_{\rm Earth,\perp}$ over the same period. No correlation was found between the observed $\eta$ variations and the Earth's annual motion, suggesting that the scattering screen is unlikely to be located near the Earth. Consequently, when analyzing the scattering screen location of M13A using Equation~(\ref{eq:eta_D}), we can safely ignore the solution with $s$ close to 1. For M13C, only one $\eta$ measurement could be obtained, from the observation on 2018/10/30.

To compare the scattering screen locations of M13A and M13C, and given that M13A also has a high-precision $\eta$ measurement from the same date, we used the $\eta$ values from that observation to calculate the screen locations. Following \citet{2021NatAs...5..788Y}, we performed a Monte Carlo analysis assuming Gaussian distributions for $D$, $\mu_{\alpha}$, $\mu_{\delta}$, and $\eta$, under isotropic scattering, to derive the distributions of $D_{\rm sp} = sD$ (the screen-to-pulsar distance) for M13A and M13C, while neglecting Earth and screen velocities. The resulting values are $600 \pm 60$\,pc for M13A (consistent with \citet{zty+23}) and $972 \pm 102$\,pc for M13C. These estimates should be regarded as upper limits due to the assumption of isotropy, and they are consistent within $4\sigma$. Given that pulsar scintillation is often anisotropic, a non-zero angle between the effective velocity and the major axis of the scattering image could still allow M13A and M13C to share the same scattering screen. This is plausible given their small angular separation of only 12.4\,arcsec. Since both pulsars are isolated and their scintillation is unaffected by the Earth's annual motion, future VLBI observations will be important for constraining the anisotropic properties and determining whether they indeed share a common scattering screen.

%Unlike M13A and C, M13D is in a binary system with an orbital inclination very close to 90~deg. As a result, the scintillation arc curvature is expected to be strongly modulated by the binary orbital motion. From Table~\ref{tab:arc_curvature}, we find that the arc curvature of M13D varies significantly, ranging from 8044 to 20772~m$^{-1}$~mHz$^{-2}$. At present, only four $\eta$ measurements are available, which are insufficient to reliably constrain the scattering screen location. In the future, observations with more uniform orbital-phase coverage and additional $\eta$ measurements will help constrain the longitude of the ascending node, determine the full three-dimensional orbital geometry, and obtain a more accurate measurement of the scattering screen location.

\begin{table*}
\caption{Value and uncertainty of $\beta_{N}$, $\beta_{P}$, $\eta$, $\gamma$ for the arc of M13A and C}
\centering
\setlength\tabcolsep{2.0pt}
\footnotesize
\begin{tabular}{ccccccc}
\hline
  UTC& MJD & Time & $\beta_{N}$& $\beta_{P}$& $\eta$ & $\gamma$\\
  \hline
       & & min  &  &  & m$^{-1}$~mHz$^{-2}$ &  m$^{-1}$~mHz$^{-1}$\\
  \hline
&&&A & & & \\ 
2018/10/06& 58397 &228&$-1.049\pm$0.003&0.884$\pm$0.005&429.5$\pm$2.9&83.9$\pm$0.9\\
2018/10/30&58421 &169&$-$0.903$\pm$0.006&0.919$\pm$0.005&482.3$\pm$3.9&$-$8.9$\pm$0.1\\
2018/12/07&58459 & 60&$-$0.949$\pm$0.007&0.801$\pm$0.012&524.4$\pm$8.6&91.6$\pm$1.2\\
2018/12/08&58460 & 60&$-$0.940$\pm$0.008&0.939$\pm$0.007&453.3$\pm$5.1&0.73$\pm$0.01\\
2019/03/19&58561 &180&$-$0.766$\pm$0.003&1.013$\pm$0.004&509.9$\pm$2.3&$-$147.5$\pm$1.8\\ 
2019/07/20&58684 &60&$-$0.709$\pm$0.013&  & 795.9$\pm$20.8 & \\
2019/08/28&58723 &60&$-$0.744$\pm$0.010 & & 723.3$\pm$13.2& \\
2019/09/14&58740 &90&$-$0.665$\pm$0.005& &903.9$\pm$8.9& \\
2020/03/08&58916 &52&$-$0.828$\pm$0.012&1.017$\pm$0.016&471.8$\pm$10.4&$-104.8\pm$1.2\\
2020/03/25&58933 &60&$-$0.740$\pm$0.007&0.942$\pm$0.007&569.6$\pm$7.2&$-$135.1$\pm$1.6\\
2022/12/23&59936 &86&$-$0.706$\pm$0.004& & 803.2$\pm$5.7& \\
2025/03/26&60760 &138&$-$0.810$\pm$0.008& &609.6$\pm$8.9& \\
\hline 
&&&C & & & \\ 
2018/10/30&58421 &169&$-$0.710$\pm$0.005&0.729$\pm$0.006&772.9$\pm$8.5&$-$16.9$\pm$0.2\\
\hline
%&&& D& & & \\
%2018/10/30&****&169&$-$0.676$\pm$0.002&0.640$\pm$0.009&20772$\pm$311&182$\pm$2\\
%2024/11/25&****&145&$-$1.086$\pm$0.008&0.867$\pm$0.007&9490$\pm$111&517$\pm$6\\
%2025/01/26&****&145&$-$0.964$\pm$0.005&1.155$\pm$0.004&8044$\pm$53&383$\pm$5\\
%2025/02/25&****&145&$-$0.924$\pm$0.003&0.688$\pm$0.010&13978$\pm$196&816$\pm$11\\
%\hline
   \end{tabular}
   \label{tab:arc_curvature}
\end{table*}

\section{Discussions} \label{sec:diss}

\subsection{Cluster potential} \label{ssec:potential}

The observed spin period derivative ($\dot{P}_{obs}$) of a GC pulsar typically differs from its intrinsic value ($\dot{P}_{int}$) due to several acceleration contributions, including the LoS acceleration from the cluster potential ($a_{\ell,GC}$), the acceleration from the Galactic potential ($a_{\ell,g}$) and the apparent acceleration caused by the pulsar's proper motion \citep[Shklovskii effect;][]{1970Shklovskii}. These contributions can be expressed as
\begin{equation}
\small
\frac{\dot{P}_{obs}}{P} \approx \frac{\dot{P}_{\rm int}}{P} + \frac{a_{\ell,GC}}{c} + \frac{a_{\ell,g}}{c}  +  \frac{\mu^{2}D}{c}.
\label{eq:observedP1}
\end{equation}
where the last term ($\frac{\mu^{2}D}{c}$) depends on the distance ($D$) and proper motion ($\mu$) of the pulsar, and $c$ is the speed of light in vacuum \citep{1992phinney}. For each pulsar, we adopted the proper motion from the values given in our timing solutions (Table~\ref{tab:timing_solution1} and \ref{tab:timing_solution2}), and assumed a distance equal to the mean cluster distance of 7.42\,kpc \citet{gaiadr3}. The calculated $\frac{\mu^{2}D}{c}$ values of each pulsar are listed in the Table~\ref{tab:timing_solution1}. Using the Galactic mass model from \citet{2017MPJ}, the Galactic acceleration term $a_{\ell,g}$ of M13 was estimated to be around 2.4$\times$$10^{-10} $m $s^{-2}$. Typically, the intrinsic spin period derivative of a pulsar is positive. Thus, 
%\sout{by assuming that it is negligible,}
we can obtain an upper limit of LoS acceleration \edit1{$a_{\ell,\mathrm{max}}$}
%\sout{from the cluster potential} ($a_{\ell,\sout{GC,}\mathrm{max}}$)
of each pulsar as
\begin{equation}
a_{\rm \ell,\mathrm{max}} = \frac{\dot{P}_{\mathrm{obs}}}{P} c - \mu^2 D - a_{\ell,g},
\label{eq:agc}
\end{equation}

\begin{figure}
\centering
\includegraphics[width=0.5\textwidth, angle=0]{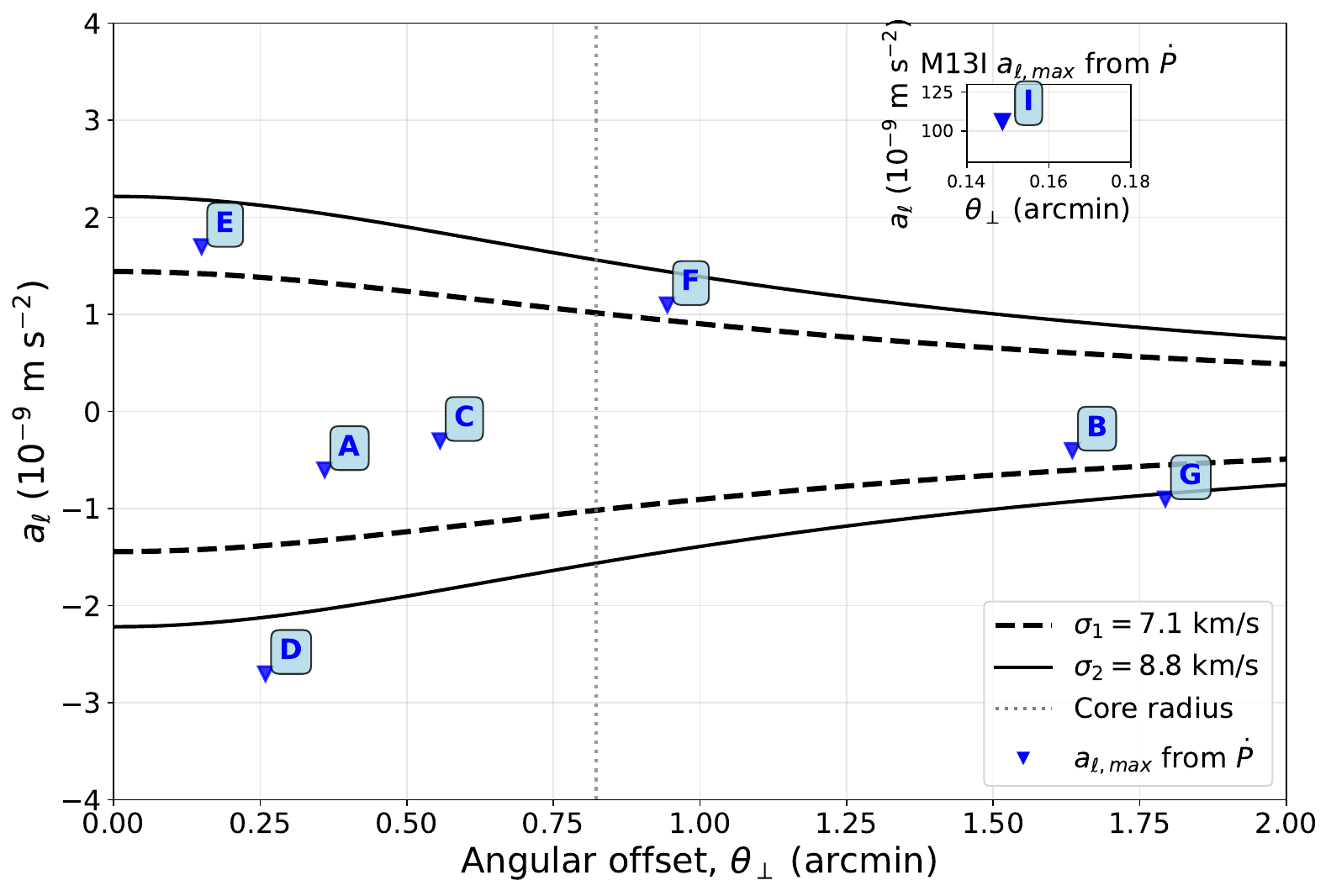}
\caption{LoS acceleration $a_{\ell}$ as a function of angular offset from the cluster center, $\theta_{\perp}$, for the M13 pulsars. The triangles denote the upper limits on the LoS acceleration due to the cluster potential, derived from the observed spin-period derivatives $\dot{P}$. The solid and dashed curves show the maximum and minimum $a_{\ell}$ predicted by the cluster potential model for two different velocity dispersions. \label{fig:potential}}
\end{figure}

Meanwhile, based on King model \citep{king1962}, the LoS acceleration due to the cluster potential can be expressed as
\begin{equation}
\left|a_{\mathrm{l,GC}}(x)\right| = \frac{9\sigma^{2} D}{\theta_c} \frac{\ell}{x^3} \left( \frac{x}{\sqrt{1+x^2}} - \sinh^{-1} x \right).
\label{eq:alGC}
\end{equation}
Here, $\ell$ is the LoS distance measured from the plane of the sky passing through the cluster center, and $x$ is the radial distance from the center normalized by the core radius, $r_{c}=\theta_{c}D$. $\sigma$ is the central stellar velocity dispersion, where two values are available: $\sigma_{1} \sim 8.8$~km/s from \citet{bh+2018} and  $\sigma_{2} \sim 7.1$~km/s from \citet{harriscat2010}.  For M13, we adopted a core angular radius of $\theta_{c} \sim 0.82$\,arcmin 
%\sout{and a central stellar velocity dispersion of $9.2$\,km~s$^{-1}$}
\citep{bh+2018}. Distance estimates to M13 were provided by \citet{bv+2021}, who reported both a mean distance of 7.4\,kpc. Using these values as inputs to Equation~(\ref{eq:alGC}), we calculated the corresponding upper and lower bounds for $a_{\mathrm{GC}}(x)$, which are shown in Figure~\ref{fig:potential}. For a LoS passing directly through the cluster center, $a_{\mathrm{GC}}(0)$ was calculated using Equation~(6) from \citet{2005ApJ...621..959F}.

The upper limit on the LoS accelerations due to the cluster potential, derived from $\dot{P}_{\rm obs}$ for each pulsar, are plotted in Figure~\ref{fig:potential}. However, the LoS accelerations of M13D and M13I are inconsistent with the potential models calculated using the central stellar velocity dispersions from either \citet{harriscat2010} or \citet{bh+2018}. The interpretation of the notable LoS acceleration of M13D will be presented in a subsequent work. M13I also exhibits a significantly positive $a_{\ell,\rm GC}$, indicating that its $\dot{P}_{\rm obs}$ is not dominated by the cluster potential. Possible explanations for this anomalous $\dot{P}_{\rm obs}$ are discussed in Section~\ref{ssec:M13I}.

%M13E was measured with $\dot{P}_{\rm b,obs}$, from which the Galactic LOS acceleration was also estimated. The LOS acceleration estimated from $\dot{P}_{\rm b,obs}$ of M13E exhibits an extremely large value of $-2.5 \times 10^{-6}$~m~s$^{-2}$, accompanied by a large $\dot{P}_{\rm b,obs}$, which exceed the predictions of the GC potential model. Given that M13E is a black widow system, where mass transfer occurs between the pulsar and its companion, the large $\dot{P}_{\rm b,obs}$ and LOS acceleration are likely attributable to the orbital evolution of this system. Furthermore, we have measured higher-order orbital period derivatives (see Table~\ref{tab:timing_solution1}), which further confirm the ongoing orbital evolution of M13E.

\subsection{RM and magnetic field} \label{ssec:rm}

For GC pulsars, while the Galactic magnetized ISM is typically the dominant contributor to the observed RM, magnetic fields and turbulent plasma on parsec scales within the cluster environment may also contribute significantly. Using the measured RMs and DMs derived from timing process in Table~\ref{tab:timing_solution1}, the LoS mean magnetic field ($\langle B_{\parallel} \rangle$) can be derived as \citep{lk04}:
\begin{equation}
\langle B_{\parallel} \rangle = 1.232 \, \mu\mathrm{G} \left( \frac{ \mathrm{RM}}{\mathrm{rad\,m^{-2}}} \right) \left( \frac{ \mathrm{DM}}{\mathrm{pc\,cm^{-3}}} \right)^{-1},
\label{eq:B}
\end{equation}
As shown in Table~\ref{tab:rm}, the values are around 0.5\,$\mu$G with modest scatter. This is in line with the expectation that these pulsars sample approximately the same magnetic-field region. 

\begin{figure}
\centering
\includegraphics[width=0.5\textwidth, angle=0]{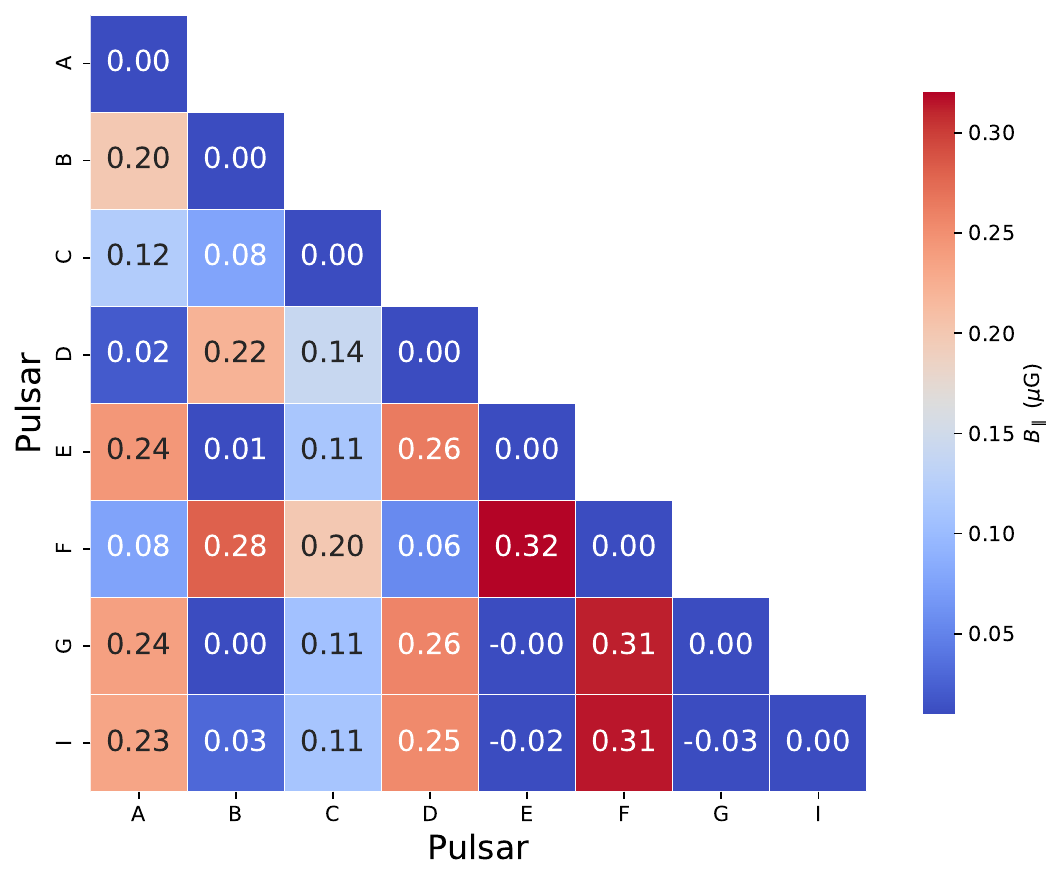}
\caption{Color map of the relative LoS magnetic field for different pulsar pairs.}
\label{fig:Bheatmap}
\end{figure}

Determining the absolute magnetic field strength intrinsic to the cluster requires an accurate subtraction of the Galactic foreground contribution to the observed RM, which is challenging. Alternatively, one can estimate the relative magnetic field between pulsars arising from the cluster environment. Differences in their RM values may result from either the different magnetic field or free-electron density within the cluster. Assuming they originate from magnetic field differences, the relative magnetic field between a pair of pulsars can be estimated as:
\begin{equation}
    \Delta\langle B_{\parallel, \rm GC} \rangle \simeq 1.232\left(\frac{\rm \Delta RM}{\rm DM}-\frac{\rm \Delta DM\times RM}{\rm DM^{2}}\right).
\end{equation}
Note that this quantity should be regarded as an approximate upper limit on the relative magnetic field. In Figure~\ref{fig:Bheatmap}, we present these values for pulsar pairs with available RM measurements. The resulting relative magnetic field between pulsars is generally less than 0.3\,$\mu$G. Considering the different LoS through the cluster, this suggests that the magnetic field within M13 is weak. This is substantially lower than the typical Galactic disk field strength of $\sim 5$\,$\mu$G \citep{wm+2002}, and also much weaker than that observed in 47 Tucanae of somewhere 
%\sout{60\,$\mu$G \citep{Abbate2020}} 
1\,$\mu$G \citep{apr+2023}, but in line with the lower end of observed Galactic halo magnetic field \citep{hav15}. 

\begin{figure}
\centering
\includegraphics[width=\textwidth, angle=0, scale=0.49]{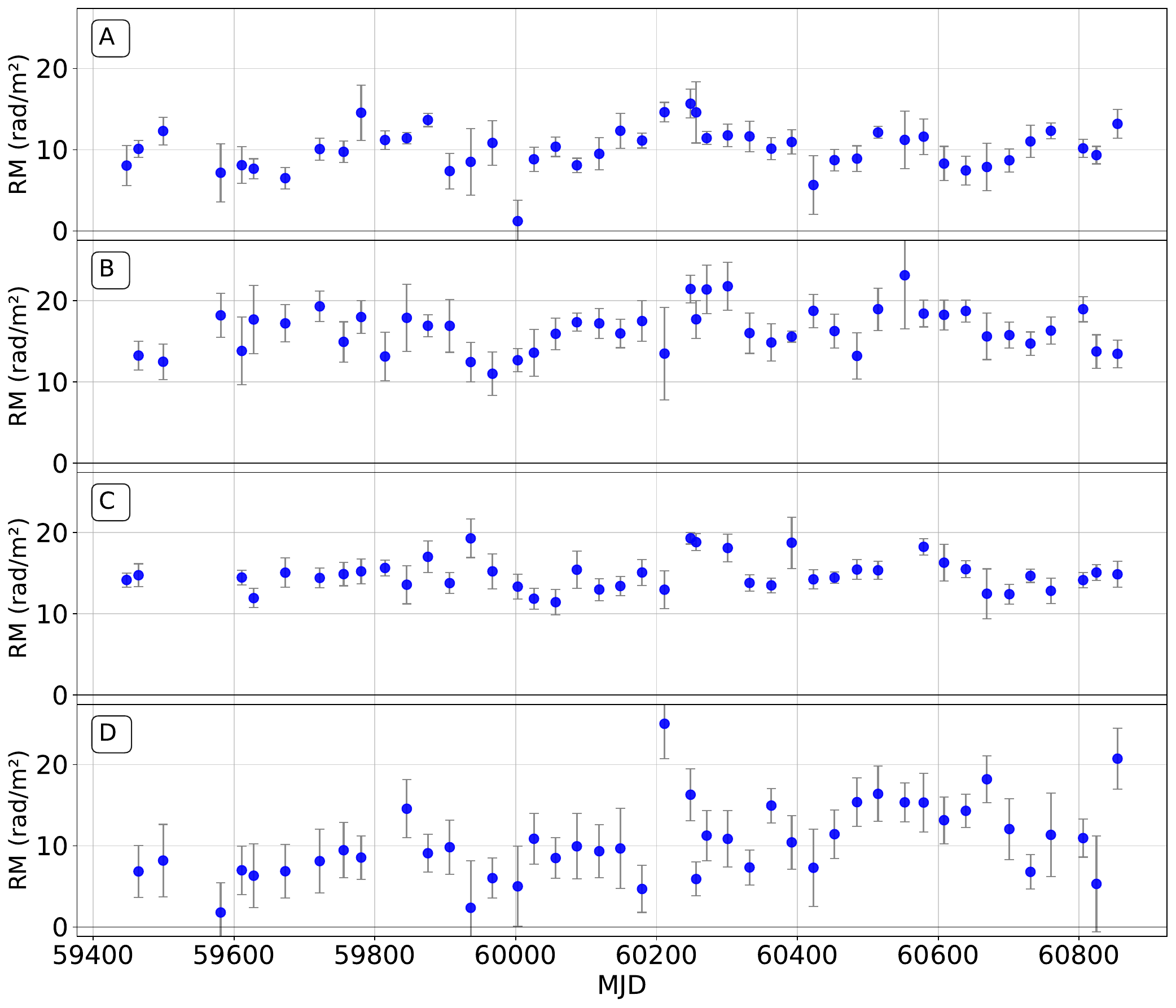}
\caption{Temporal evolution of RM for the M13 pulsars with relatively precise RM measurements. From top to bottom are M13A, M13B, M13C, and M13D, respectively. \label{fig:rm&obs}}
\end{figure}

In the above discussion, we used time-averaged RM values for each pulsar. However, we also identified temporal RM variations in some pulsars, as shown in Figure~\ref{fig:rm&obs}. A Lomb–Scargle analysis of these variations revealed evidence for a quasi-periodic signal of approximately one year in M13A and M13C, suggesting a possible link to the Earth's orbital motion around the Sun. We also examined the potential contribution from the ionosphere, however, the observed trend persists after removing this component. The origin of the observed RM variations therefore remains unclear and warrants further investigation with a longer temporal baseline.
%At L-band frequencies, however, the ionospheric effect is expected to be small--approximately 0.3\,rad~m$^{-2}$, scaling from a 3\,rad~m$^{-2}$ variation observed in the LOFAR data at\,100 MHz \citep{p+2019}, given the $\nu^{-2}$ scaling of RM \citep{lk04}. The origin of the observed RM variations therefore remains unclear and warrants further investigation with a longer temporal baseline.

%\begin{figure}
%\centering
%\includegraphics[width=\textwidth, angle=0, scale=0.49]{img/DM_RM_vs_theta.pdf}
%\caption{Measured RM and DM as a function of the angular offset from the cluster center, $\theta_{\perp}$.}
%\label{fig:rmdm}
%\end{figure}

\subsection{Proper motions}\label{ssec:pm}

\begin{figure}
\centering
\includegraphics[width=\textwidth, angle=0, scale=0.49]{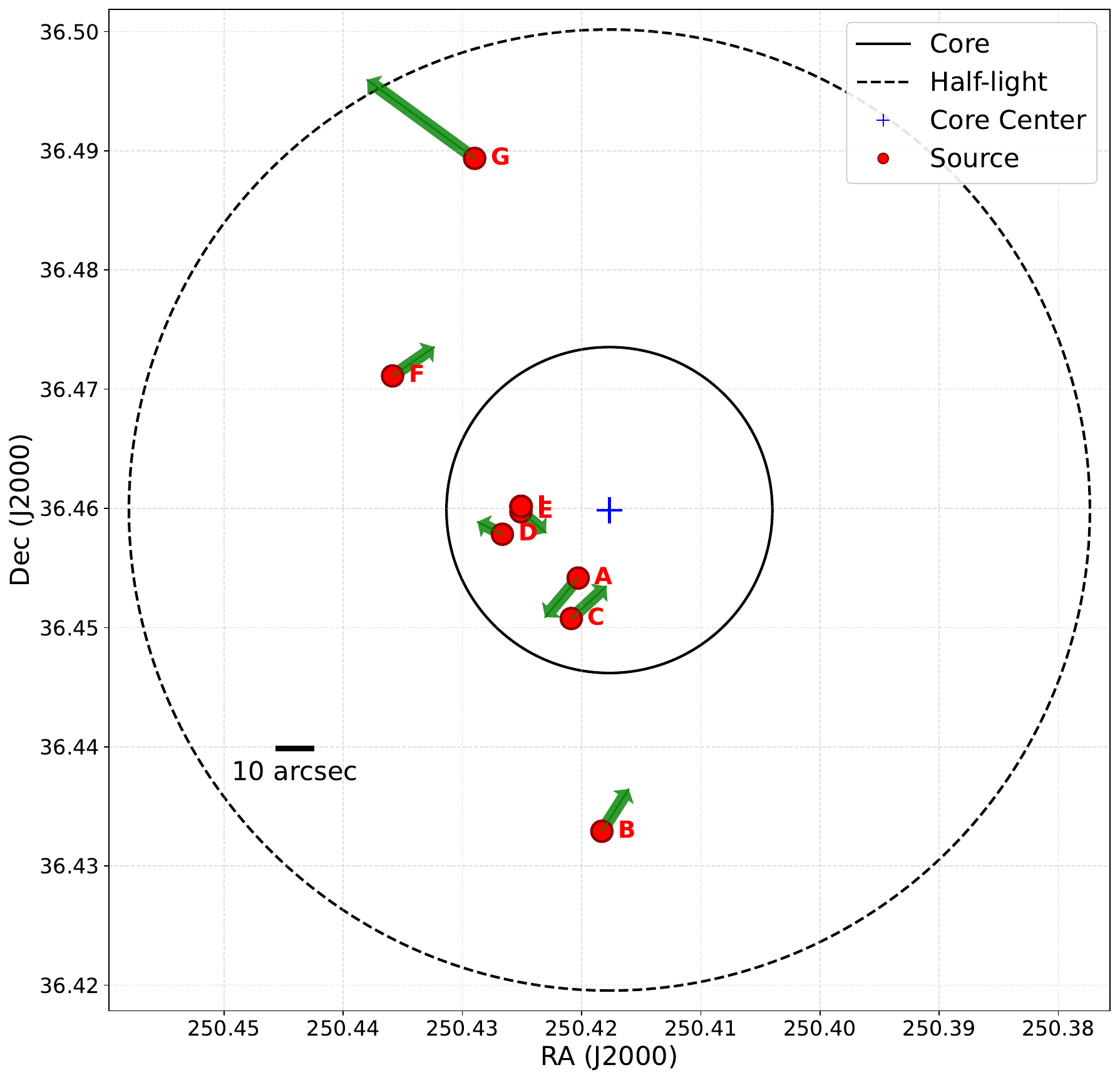}
\caption{Projected positions of the M13 pulsars (red dots). The green arrows represent the proper motions of each pulsar in the cluster reference frame. The direction of each arrow indicates the proper motion direction, while its length is proportional to the proper motion amplitude, scaled by a factor of 50,000 for better visualization. The core and half-light radii of M13 were adopted from \citet{bh+2018}, and the coordinates of the cluster center were taken from \citet{harriscat2010}. \label{fig:pm_direc}}
\end{figure}

In this work, we precisely measured the proper motions of M13A through M13G, which are listed in Tables~\ref{tab:timing_solution1} and~\ref{tab:timing_solution2}. The weighted mean proper motion of these pulsars is$\mu_{\alpha}= -3.144\pm0.007$\,mas/yr and $\mu_{\delta} = -2.57\pm0.1$\,mas/yr. These values are consistent with the mean proper motion of M13 determined by \citet{bv+2021} from optical observations of the stars, who reported $\mu_{\alpha} = -3.149 \pm 0.02$\,mas/yr and $\mu_{\delta} = -2.42 \pm 0.02$\,mas/yr. For each pulsar $i$, we define the relative proper motion $\Delta \mu_i = \mu_{\mathrm{psr},i} - \mu_{\mathrm{clu}}$ as the difference between the measured absolute proper motion of the pulsar and the mean proper motion of the host cluster. Figure~\ref{fig:pm_direc} presents the relative proper motions of each pulsar in the cluster reference frame, revealing distinct directional distributions within the cluster.

We then used the relative proper motions to estimate the velocity dispersion of these pulsars. To this end, we employed a maximum likelihood estimation (MLE) following the approach described in \citet{gaiadr3}. The observed relative motions were modeled as $\Delta \mu_i = \mu_{\mathrm{int},i} + \epsilon_i$, where $\mu_{\mathrm{int},i}$ denotes the intrinsic relative proper motion of the pulsar with respect to the cluster reference frame, assumed to follow a zero-centered Gaussian distribution with an unknown standard deviation $\sigma_{\mathrm{int}}$, $\mu_{\mathrm{int},i} \sim \mathcal{N}(0, \sigma_{\mathrm{int}}^2)$. The term $\epsilon_i$ represents the measurement error, modeled as a Gaussian distribution $\mathcal{N}(0, \sigma_{\mathrm{err},i}^2)$ with known variance $\sigma_{\mathrm{err},i}^2 = \sigma_{\mathrm{psr},i}^2 + \sigma_{\mathrm{clu}}^2$, which combines the individual pulsar proper-motion uncertainty and the uncertainty in the mean cluster proper motion. The likelihood function for the dispersion parameter $\sigma_{\mathrm{int}}$ is given by
\begin{equation}
    \ln \mathcal{L}(\sigma_{\mathrm{int}}) = -\frac{1}{2} \sum_{i=1}^{N} \left[ \ln\!\left(\sigma_{\mathrm{int}}^2 + \sigma_{\mathrm{err},i}^2\right) + \frac{\Delta \mu_i^2}{\sigma_{\mathrm{int}}^2 + \sigma_{\mathrm{err},i}^2} \right].
\end{equation}
Maximizing this likelihood yielded a velocity dispersion of $\hat{\sigma}_{\mathrm{int}} = 8.84$\,km~s$^{-1}$.
This value is slightly higher than the velocity dispersion of $7.1$\,km~s$^{-1}$ reported by \citet{harriscat2010}, and approaches the 1-$\sigma$ upper limit of $\lesssim 8.8$\,km~s$^{-1}$ from \citet{bh+2018}, both of which are based on optical stellar observations. The slightly larger dispersion could be expected from the natal kick of the pulsars at their birth \citep{l+08}, which is still not completely erased by the dynamical evolution within the cluster.
%This value is slightly higher than the previously reported dispersions of $\lesssim 8$\,km~s$^{-1}$ \citep{gaiadr3} and $7.1$\,km~s$^{-1}$ \citep{harriscat2010} of M13, based on optical observations of stars but inconsistent with the value presented by \citet{bh+2018}. %The slightly larger dispersion could be expected from the natal kick of the pulsars at their birth \citep{l+08}, which is still not completely erased by the dynamical evolution within the cluster.

\begin{figure}
\centering
\includegraphics[width=0.5\textwidth, angle=0]{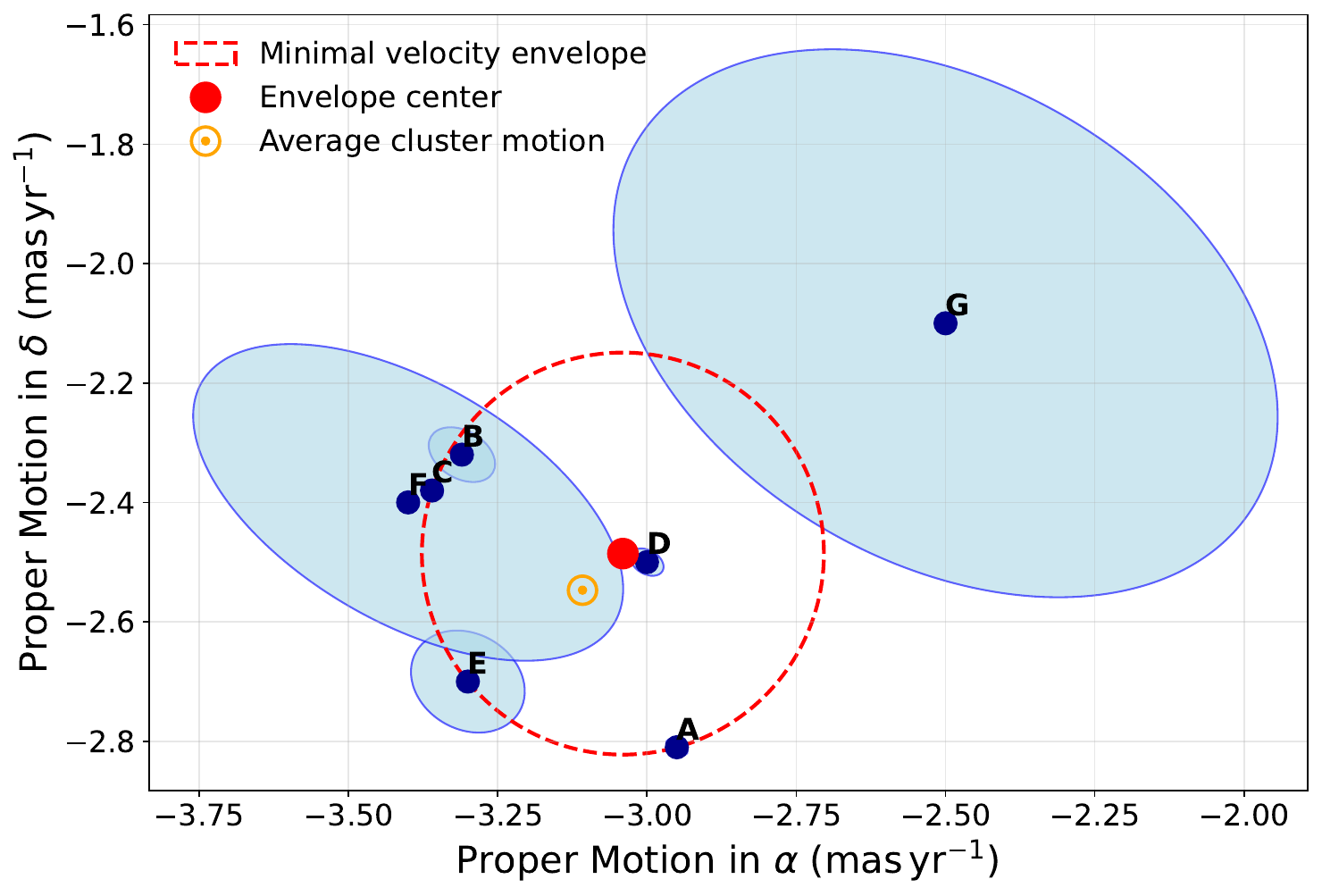}
\caption{Proper motions of M13A to M13G with 1-$\sigma$ uncertainties. The red dash circle is the minimal proper motion envelope determined using pulsars M13A, M13C and M13E. The red dot is the center of this envelope. The orange $\odot$ symbol is the mean proper motion of the cluster, which is adopted from \citet{bv+2021}.}
\label{fig:pm}
\end{figure}

\citet{frk+17} introduced a method to estimate the overall motion of a GC by fitting the proper motions of its pulsars within the smallest possible velocity envelope, defined by the pulsars located at the outermost extents of the proper-motion distribution. Figure~\ref{fig:pm} presents such a proper-motion diagram for M13, based on the measurements of M13A through M13G. Here we used pulsars M13A, M13C, and M13E to determine the minimal envelope; M13F and M13G were excluded due to their larger uncertainties. The resulting envelope radius is 0.34\,mas/yr, corresponding to a velocity of 16.5\,km/s at an assumed cluster distance of 7.4\,kpc \citep{gaiadr3}. The center of the envelope is located at $\mu_{\alpha}$ = -3.04 mas/yr and $\mu_{\delta}$ = -2.39 mas/yr. This estimate is consistent with the mean proper motion of M13 reported by \citet{bv+2021} within 1\(\sigma\).

\subsection{The Single–Binary Encounter Rate} \label{ssec:encounter}

The number of low-mass X-ray binaries (LMXBs) and MSPs in GCs correlates with the total stellar encounter rate ($\Gamma$). However, the characteristics of pulsar populations vary significantly from cluster to cluster. Some clusters are dominated by binary pulsars (e.g., 47 Tucanae), while others host predominantly isolated pulsars and exotic systems resulting from exchange encounters (e.g., M15 and NGC 6397). To explain these differences, \citet{2014VF} introduced a second dynamical parameter, the single-binary encounter rate ($\gamma$), which they identified as the key factor governing the dynamical evolution of binary pulsars and the resulting diversity of pulsar populations in GCs:
\begin{equation}
\gamma \propto    \frac{\sqrt{\rho_{\mathrm{c,m}/ \frac{M}{L}}}}{r_{\mathrm{c}}},
\label{eq:gamma}
\end{equation}
where $\rho_{\mathrm{c,m}}$ is the central mass density, $\frac{M}{L}$ is the mass-to-light ratio, $r_{\mathrm{c}}$ is the core radius in parsecs.
%\sout{ , and $C$ is a constant}

Using Gaia-based results for M13 from \citet{bh+2018}, with $\rho_{\mathrm{c,m}} = 3.8 \times 10^3,M_\odot,\mathrm{pc}^{-3}$, $M/L = 2.61$, and $r_{\mathrm{c}} = 1.58\,\mathrm{pc}$, we derived a normalized single-binary encounter rate of $\gamma = 0.3$ (relative to $\gamma_{\mathrm{M4}}$, following the convention in \citet{2014VF}). This value is slightly lower than the $\gamma = 0.5$ reported by \citet{2014VF}, but it does not change the classification of M13 as a cluster with a low single-binary encounter rate. According to the predictions of \citet{2014VF}, M13 should host a pulsar population characterized by a predominance of binary pulsars with low orbital eccentricities, a scarcity of isolated pulsars, an absence of exchange products, and no ``young'' long-period pulsars. Most of these features are consistent with our observational results. However, half of the known binary pulsars, M13D, M13E, M13G and M13I, exhibit mild eccentricities, and two isolated MSPs (M13A and M13C) have been found in M13. These findings suggest that exchange products may in fact exist in M13.

\subsection{Orbital properties of M13I}\label{ssec:M13I}
\subsubsection{Spin period derivative of M13I}
\begin{figure}
\centering
\includegraphics[width=0.5\textwidth, angle=0]{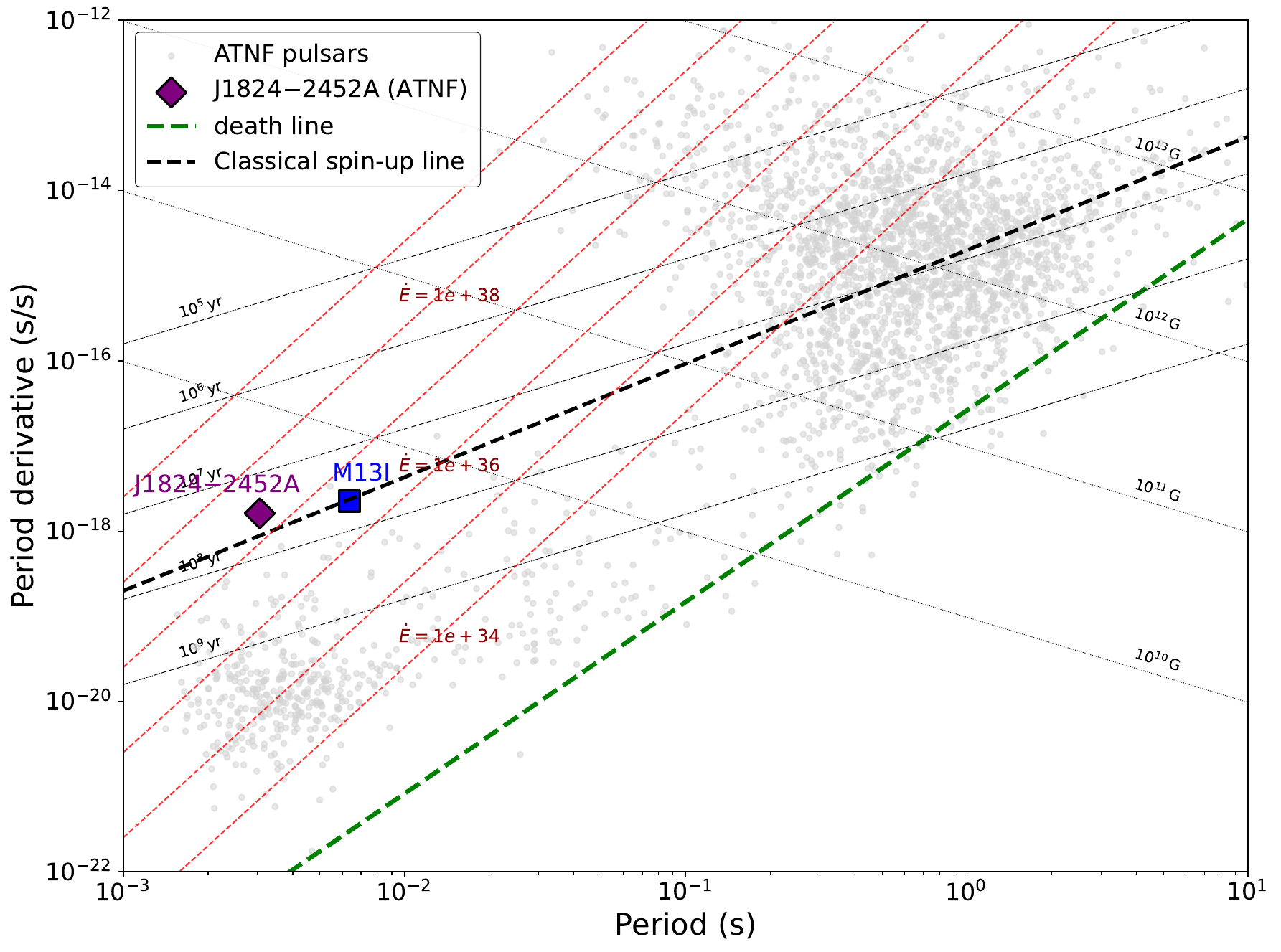}
\caption{$P$--$\dot{P}$ diagram highlight the position of M13I with the blue square mark. The parameters of PSR~J0435+3233 (red star) were obtained from \citet{wwy2026}. For the rest pulsars including PSR~J1824$-$2452A (purple diamond), they were taken from the ATNF pulsar catalogue \citep{mhth05}.}
\label{fig:ppdot}
\end{figure}

M13I exhibits a spin period derivative of $\dot{P}_{\rm obs} \approx 2.2676(2) \times 10^{-18}$~s/s. For a typical MSP, the intrinsic spin-down rate is generally on the order of $10^{-20}$ to $10^{-19}$~s/s \citep{mhth05}. The $\dot{P}_{\rm obs}$ of M13I is therefore approximately one to two orders of magnitude higher than these typical values (See Figure~\ref{fig:ppdot}). It is worth noting, however, that some pulsars may indeed exhibit high spin-down rates due to various reasons. For instance, \citet{wwy2026} reported that PSR~J0435+3233 has an exceptionally high $\dot{P}_{\rm obs}$ of $4.8775101(2) \times 10^{-17}$~s/s, which is 20 times larger than that of M13I. Later, \citet{fcb+26} and \citet{yhy+26} claim that the high spin-down rate is caused by varying acceleration due to a tertiary in a wide orbit. Besides, PSR~J1824$-$2452A in GC M28 also exhibits a $\dot{P}_{\rm obs}$ of $1.618856(3) \times 10^{-18}$~s/s\citep{jgk+13}, similar to that of M13I (see Table~\ref{tab:timing_solution1}). It also shows significant red noise, $\gamma$-ray emission, giant pulses, and a glitch. All of these properties suggest that PSR~J1824$-$2452A is an energetic pulsar, and that its large $\dot{P}$ is predominantly intrinsic. In the $P$--$\dot{P}$ diagram (see Figure~\ref{fig:ppdot}), M13I lies close to the classical spin-up line \citep{bv+1991} and near PSR~J1824$-$2452A. We therefore cannot exclude the possibility that M13I also has a large intrinsic $\dot{P}$. If M13I is similar to PSR~J1824$-$2452A, it would be worthwhile to search for its $\gamma$-ray emission.

Alternatively, if the $\dot{P}_{\rm obs}$ of M13I is mostly attributable to an external gravitational field, its would correspond to a LoS acceleration of $a_\ell\simeq1.1 \times 10^{-7}$~m/s$^{2}$. As suggested in Figure~\ref{fig:potential}, this value is two orders of magnitude larger than the maximum LoS acceleration expected from the gravitational potential of M13 itself. If this acceleration is primarily caused by a third body on an outer orbit, similar to the case of PSR B1620$-$26 in M4 \citep{tac+1999}, the mass of third body ($M_{\rm 3}$) and its outer orbital period ($P_{\rm out}$) would follow Kepler's third law: $P_{\rm out} = 2\pi G M_{\rm 3} / a_\ell^{3/2}$. For $P_{\rm out}$ ranging from 1 to $10^6$~yr, the corresponding $M_{\rm 3}$ would lie between $\sim 10^{-24}$ and $10^{-18}$\,$M_\odot$, which is comparable to the mass of an asteroid. Conversely, if $M_{\rm 3}$ were as massive as a Jupiter-mass planet ($\sim 10^{-3}~M_\odot$), the implied $P_{\rm out}$ would exceed $10^{20}$\,yr, far longer than the age of the Universe. A stellar-mass third body would require even more extreme orbital periods. Thus, if a third body is responsible, it would most likely have an asteroid-like mass and reside on a very wide orbit.

\subsubsection{Eccentricity of M13I}

M13I has an orbital eccentricity of approximately $0.064$, which is very unlikely to have arisen from the intrinsic evolution of the binary system itself \citep[e.g.,][]{ts99a}. According to the tidal freeze-out theory from \citet{1992phinney}, the expected residual eccentricity for a binary with an orbital period $P_{\rm b} = 18.23$\,days is
\begin{equation}
e_{\mathrm{tidal}} \sim 1.5 \times 10^{-4} \times \left(\frac{P_{\rm b}}{100\ \mathrm{days}}\right) \approx 2.7 \times 10^{-5},
\end{equation}
which is roughly four orders of magnitude smaller than the observed eccentricity of M13I.

This suggests that an external mechanism is likely responsible for the elevated eccentricity, such as dynamical encounters with passing stars in the dense core of the cluster. The maximum eccentricity that can be imparted by a single encounter is given by $e_{\mathrm{max}} = M_p/(M_b+M_p)$ \citep{1992phinney}. For a binary with total mass $M_b = 2.0\,M_\odot$, the minimum mass required for the perturbing body to induce an eccentricity of $0.064$ is $M_p \approx 0.14\,M_\odot$. Thus, the eccentricity of M13I could well be produced by a single encounter. Meanwhile, the cross section for encounters with such low-mass perturbers, estimated using Equation (5.5) of \citet{1992phinney}, is negligibly small. Therefore, the perturbation likely originated from a more massive body. 

%\citet{1992phinney} also discussed a more violent process, exchange encounters, in which a passing star replaces one object in the binary. Such exchanges typically produce highly eccentric orbits, with a median eccentricity of $e\sim 0.7$. This is clearly too large to explain the moderate eccentricity of M13I ($e = 0.064$). Moreover, exchange encounters impart a recoil to the binary to balance the momentum of the ejected star, often ejecting the binary to the outskirts of the GC core region or even half-mass radius. However, M13I is one of the two pulsars located closest to the center of the GC, inconsistent with a large recoil. These considerations suggest that M13I may have followed a different evolutionary pathway than typical binaries in GCs.

\section{Conclusion} \label{sec:con}

In this paper, we carried out an in-depth study of eight MSPs in the GC M13, using 6.7 years of observations with FAST. Our main findings are summarized as follows.

We measured the RMs of these pulsars from their polarization profiles and derived the LoS magnetic field strength of $\sim0.5\,\mu\mathrm{G}$ toward the cluster. 
%\sout{ Their DMs indicate the presence of intra-cluster gas within M13.}
 The differential RMs and DMs across the pulsar sample suggest that the cluster hosts a weak internal magnetic environment, with field strength variations between pulsars of less than $0.3\,\mu\mathrm{G}$.

From our Bayesian timing analysis, we obtained timing solutions for eight M13 pulsars (M13A--M13I, except for M13H), with broadly improved measurement precision in spin, astrometric positions, and binary parameters. For the black-widow system M13E, we measured orbital frequency derivatives up to seventh order, indicative of ongoing orbital evolution. Noise analysis revealed no significant red noise in the timing residuals.

The LoS accelerations of the M13 pulsars derived from their $\dot{P}_{\rm obs}$ favour a cluster potential predicted using the velocity dispersion of 8.8\,km/s presented by  \citet{bh+2018}. The velocity dispersion of the M13 pulsars is also consistent with the value from \citet{bh+2018}. M13I exhibits a $\dot{P}_{\rm obs}$ one to two orders of magnitude larger than typical MSPs, implying either an acceleration of $\sim 1.1\times 10^{-7}\,\mathrm{m\,s^{-2}}$ from an external body, or an intrinsically energetic pulsar. Its orbital eccentricity ($e = 0.064$) is four orders of magnitude larger than the tidal freeze-out prediction, and likely results from dynamical interactions in the dense cluster core.

Scintillation analysis of M13A and M13C yielded average scintillation bandwidths of $12.9\pm4.4$\,MHz and $9.3\pm3.0$\,MHz, corresponding to scintillation strengths of 9.8 and 11.6, respectively. These values confirm that both pulsars are in the strong scintillation regime. The inferred upper limits of the screen-to-pulsar distances are $600\pm60$\,pc for M13A and $972\pm102$\,pc for M13C, consistent within $4\sigma$, suggesting that the two pulsars may probe a common scattering structure. Given the anisotropic nature of scintillation, a non-zero angle between the effective velocity and the major axis of the scattering image could naturally account for the difference in the inferred screen locations.

Our results highlight the unique power of multi-pulsar timing in GCs for probing cluster dynamics, magnetic field structures, and the interstellar medium on small angular scales. Future observations with improved timing precision and more frequent monitoring, particularly of scintillation arcs and RM variations, will enable tighter constraints on the three-dimensional distribution of pulsars, ionized gas and magnetic fields within M13.

%By combining DMs and observed period derivatives, we constructed a three-dimensional distribution of pulsars within the cluster. Seven of the eight pulsars follow the expected anti-correlation between DM and $(\dot{P}/P)_{\rm obs}$. The exception, M13E, exhibits a larger DM but a positive $(\dot{P}/P)_{\rm obs}$, which we attribute to the ionised outflow from its companion star.

%From the proper motions of M13A to M13G, we derived an unweighted mean proper motion of $\mu_{\alpha} = -3.10\,\mathrm{mas\,yr^{-1}}$ and $\mu_{\delta} = -2.42\,\mathrm{mas\,yr^{-1}}$, consistent with previous estimates. The minimal proper motion envelope method yields a cluster velocity dispersion of $15.7\,\mathrm{km\,s^{-1}}$.

\section{Data availability}
The data from this work are available at the FAST data center, and instructions for accessing the data can be found at  \url{https://fast.bao.ac.cn/cms/article/129/}.  The TOAs from this work can be shared upon reasonable request by emailing the corresponding authors.

\section*{Acknowledgments}
We thank Dr. Tim Sprenger for fruitful discussion. This work is sponsored by the National Natural Science Foundation of China (NSFC) project (No. 12288102). LW acknowledge financial support from the Shanghai Post-doctoral Excellence Program(2025356). JY was supported by the National Science Foundation of Xinjiang Uygur Autonomous Region (2022D01D85), the CAS Project for Young Scientists in Basic Research (YSBR-063), the Tianshan talents program (2022TSYCLJ0059, 2023TSYCTD0013), and the Chinese Academy of Sciences (CAS) ``Light of West China" Program (No. xbzg-zdsys-202410 and No. 2022-XBQNXZ-015). JY and FK acknowledge the Major Science and Technology Program of Xinjiang Uygur Autonomous Region ($2022A03013-2$). YL acknowledge financial support from the Shanghai Post-doctoral Excellence Program(2025837). This work made use of the data from FAST (Five-hundred-meter Aperture Spherical radio Telescope). FAST is a Chinese national mega-science facility, operated by National Astronomical Observatories, Chinese Academy of Sciences.   

% there are some repetitive acknowledgnents between Zhengwei and mine and I do not repeat them. 
%\end{acknowledgments}

\vspace{5mm}
\facilities{FAST}


\software{DSPSR \citep{dspsr2011},  
          PSRCIVE \citep{psrchive}, 
          TEMPO2 \citep{tempo22006},
          TEMPONEST \citep{lah+14}
          }

\bibliographystyle{aasjournal}
\bibliography{journals,psrrefs-p1,psrrefs-p2,modrefs-p1,modrefs-p2,2024,2025,2026,sample631,ISS}

\begin{thebibliography}{}
\expandafter\ifx\csname natexlab\endcsname\relax\def\natexlab#1{#1}\fi
\providecommand{\url}[1]{\href{#1}{#1}}
\providecommand{\dodoi}[1]{doi:~\href{http://doi.org/#1}{\nolinkurl{#1}}}
\providecommand{\doeprint}[1]{\href{http://ascl.net/#1}{\nolinkurl{http://ascl.net/#1}}}
\providecommand{\doarXiv}[1]{\href{https://arxiv.org/abs/#1}{\nolinkurl{https://arxiv.org/abs/#1}}}

\bibitem[{{Abbate} {et~al.}(2018){Abbate}, {Possenti}, {Ridolfi}, {Freire}, {Camilo}, {Manchester}, \& {D'Amico}}]{apr+2018}
{Abbate}, F., {Possenti}, A., {Ridolfi}, A., {et~al.} 2018, \mnras, 481, 627, \dodoi{10.1093/mnras/sty2298}

\bibitem[{{Abbate} {et~al.}(2020){Abbate}, {Possenti}, {Tiburzi}, {Barr}, {van Straten}, {Ridolfi}, \& {Freire}}]{Abbate2020}
{Abbate}, F., {Possenti}, A., {Tiburzi}, C., {et~al.} 2020, Nature Astronomy, 4, 704, \dodoi{10.1038/s41550-020-1030-6}

\bibitem[{{Abbate} {et~al.}(2023){Abbate}, {Possenti}, {Ridolfi}, {Venkatraman Krishnan}, {Buchner}, {Barr}, {Bailes}, {Kramer}, {Cameron}, {Parthasarathy}, \& et~al.}]{apr+2023}
{Abbate}, F., {Possenti}, A., {Ridolfi}, A., {et~al.} 2023, \mnras, 518, 1642, \dodoi{10.1093/mnras/stac3248}

\bibitem[{{Bak Nielsen} {et~al.}(2020){Bak Nielsen}, {Janssen}, {Shaifullah}, {Verbiest}, {Champion}, {Desvignes}, {Guillemot}, {Karuppusamy}, {Kramer}, {Lyne}, {Possenti}, {Stappers}, {Bassa}, {Cognard}, {Liu}, \& {Theureau}}]{bjs+20}
{Bak Nielsen}, A.-S., {Janssen}, G.~H., {Shaifullah}, G., {et~al.} 2020, \mnras, 494, 2591, \dodoi{10.1093/mnras/staa874}

\bibitem[{{Baumgardt} \& {Hilker}(2018)}]{bh+2018}
{Baumgardt}, H., \& {Hilker}, M. 2018, \mnras, 478, 1520, \dodoi{10.1093/mnras/sty1057}

\bibitem[{{Baumgardt} \& {Vasiliev}(2021)}]{bv+2021}
{Baumgardt}, H., \& {Vasiliev}, E. 2021, \mnras, 505, 5957, \dodoi{10.1093/mnras/stab1474}

\bibitem[{{Bhat} {et~al.}(1999){Bhat}, {Rao}, \& {Gupta}}]{Bhat1999}
{Bhat}, N.~D.~R., {Rao}, A.~P., \& {Gupta}, Y. 1999, \apjs, 121, 483, \dodoi{10.1086/313198}

\bibitem[{{Bhattacharya} \& {van den Heuvel}(1991)}]{bv+1991}
{Bhattacharya}, D., \& {van den Heuvel}, E.~P.~J. 1991, \physrep, 203, 1, \dodoi{10.1016/0370-1573(91)90064-S}

\bibitem[{{Calura} {et~al.}(2015){Calura}, {Few}, {Romano}, \& {D'Ercole}}]{2015CFC}
{Calura}, F., {Few}, C.~G., {Romano}, D., \& {D'Ercole}, A. 2015, \apjl, 814, L14, \dodoi{10.1088/2041-8205/814/1/L14}

\bibitem[{{Camilo} \& {Rasio}(2005)}]{cf+2005}
{Camilo}, F., \& {Rasio}, F.~A. 2005, in Astronomical Society of the Pacific Conference Series, Vol. 328, Binary Radio Pulsars, ed. F.~A. {Rasio} \& I.~H. {Stairs}, 147, \dodoi{10.48550/arXiv.astro-ph/0501226}

\bibitem[{{Cohen} \& {Mel{\'e}ndez}(2005)}]{2005CM}
{Cohen}, J.~G., \& {Mel{\'e}ndez}, J. 2005, \aj, 129, 303, \dodoi{10.1086/426369}

\bibitem[{{Cordes} {et~al.}(2006){Cordes}, {Rickett}, {Stinebring}, \& {Coles}}]{crs+06}
{Cordes}, J.~M., {Rickett}, B.~J., {Stinebring}, D.~R., \& {Coles}, W.~A. 2006, \apj, 637, 346, \dodoi{10.1086/498332}

\bibitem[{Freire {et~al.}(2001)Freire, Kramer, Lyne, Camilo, Manchester, \& D'Amico}]{fkl+01}
Freire, P.~C., Kramer, M., Lyne, A.~G., {et~al.} 2001, Astrophys.~J.~Let., 557, L105

\bibitem[{{Freire}(2013)}]{freire2013}
{Freire}, P. C.~C. 2013, in IAU Symposium, Vol. 291, Neutron Stars and Pulsars: Challenges and Opportunities after 80 years, ed. J.~{van Leeuwen}, 243--250, \dodoi{10.1017/S1743921312023770}

\bibitem[{{Freire} {et~al.}(2026){Freire}, {Clark}, {Bassa}, {Voisin}, {van Haasteren}, {Nieder}, \& {Stappers}}]{fcb+26}
{Freire}, P. C.~C., {Clark}, C.~J., {Bassa}, C.~G., {et~al.} 2026, arXiv e-prints, arXiv:2607.27462, \dodoi{10.48550/arXiv.2607.27462}

\bibitem[{{Freire} {et~al.}(2005){Freire}, {Hessels}, {Nice}, {Ransom}, {Lorimer}, \& {Stairs}}]{2005ApJ...621..959F}
{Freire}, P. C.~C., {Hessels}, J. W.~T., {Nice}, D.~J., {et~al.} 2005, \apj, 621, 959, \dodoi{10.1086/427748}

\bibitem[{{Freire} {et~al.}(2017){Freire}, {Ridolfi}, {Kramer}, {Jordan}, {Manchester}, {Torne}, {Sarkissian}, {Heinke}, {D'Amico}, {Camilo}, {Lorimer}, \& {Lyne}}]{frk+17}
{Freire}, P.~C.~C., {Ridolfi}, A., {Kramer}, M., {et~al.} 2017, MNRAS, 471, 857, \dodoi{10.1093/mnras/stx1533}

\bibitem[{{Grundahl} {et~al.}(1998){Grundahl}, {VandenBerg}, \& {Andersen}}]{1998GFD}
{Grundahl}, F., {VandenBerg}, D.~A., \& {Andersen}, M.~I. 1998, \apjl, 500, L179, \dodoi{10.1086/311419}

\bibitem[{{Harris}(1998)}]{harris1998}
{Harris}, W.~E. 1998, in Astronomical Society of the Pacific Conference Series, Vol. 136, Galactic Halos, ed. D.~{Zaritsky}, 33, \dodoi{10.48550/arXiv.astro-ph/9801201}

\bibitem[{{Harris}(2010)}]{harriscat2010}
{Harris}, W.~E. 2010, arXiv e-prints, arXiv:1012.3224, \dodoi{10.48550/arXiv.1012.3224}

\bibitem[{{Haverkorn}(2015)}]{hav15}
{Haverkorn}, M. 2015, in Astrophysics and Space Science Library, Vol. 407, Magnetic Fields in Diffuse Media, ed. A.~{Lazarian}, E.~M. {de Gouveia Dal Pino}, \& C.~{Melioli}, 483, \dodoi{10.1007/978-3-662-44625-6_17}

\bibitem[{{Hobbs} {et~al.}(2006){Hobbs}, {Edwards}, \& {Manchester}}]{tempo22006}
{Hobbs}, G.~B., {Edwards}, R.~T., \& {Manchester}, R.~N. 2006, \mnras, 369, 655, \dodoi{10.1111/j.1365-2966.2006.10302.x}

\bibitem[{{Jacoby} {et~al.}(2006){Jacoby}, {Cameron}, {Jenet}, {Anderson}, {Murty}, \& {Kulkarni}}]{jcj+2006}
{Jacoby}, B.~A., {Cameron}, P.~B., {Jenet}, F.~A., {et~al.} 2006, \apjl, 644, L113, \dodoi{10.1086/505742}

\bibitem[{{Jiang} {et~al.}(2019){Jiang}, {Yue}, {Gan}, {Yao}, {Li}, {Pan}, {Sun}, {Yu}, {Liu}, {Tang}, {Qian}, {Lu}, {Yan}, {Peng}, {Zhang}, {Wang}, {Li}, {Li}, \& {FAST Collaboration}}]{2019SCPMA..6259502J}
{Jiang}, P., {Yue}, Y., {Gan}, H., {et~al.} 2019, Science China Physics, Mechanics, and Astronomy, 62, 959502, \dodoi{10.1007/s11433-018-9376-1}

\bibitem[{{Johnson} {et~al.}(2013){Johnson}, {Guillemot}, {Kerr}, {Cognard}, {Ray}, {Wolff}, {B{\'e}gin}, {Janssen}, {Romani}, {Venter}, {Grove}, {Freire}, {Wood}, {Cheung}, {Casandjian}, {Stairs}, {Camilo}, {Espinoza}, {Ferrara}, {Harding}, {Johnston}, {Kramer}, {Lyne}, {Michelson}, {Ransom}, {Shannon}, {Smith}, {Stappers}, {Theureau}, \& {Thorsett}}]{jgk+13}
{Johnson}, T.~J., {Guillemot}, L., {Kerr}, M., {et~al.} 2013, \apj, 778, 106, \dodoi{10.1088/0004-637X/778/2/106}

\bibitem[{{King}(1962)}]{king1962}
{King}, I. 1962, \aj, 67, 471, \dodoi{10.1086/108756}

\bibitem[{{Koljonen} \& {Linares}(2025)}]{kl25}
{Koljonen}, K. I.~I., \& {Linares}, M. 2025, \apj, 994, 8, \dodoi{10.3847/1538-4357/ae08a5}

\bibitem[{{Lentati} {et~al.}(2014){Lentati}, {Alexander}, {Hobson}, {Feroz}, {van Haasteren}, {Lee}, \& {Shannon}}]{lah+14}
{Lentati}, L., {Alexander}, P., {Hobson}, M.~P., {et~al.} 2014, MNRAS, 437, 3004, \dodoi{10.1093/mnras/stt2122}

\bibitem[{{Li} {et~al.}(2025){Li}, {Wang}, {Qian}, {Zhang}, {Chen}, {Yin}, {Li}, {Dai}, {Eatough}, {Li}, {Jiang}, {Zhang}, {Li}, {Lian}, {Wu}, {Liu}, {Liu}, \& {Pan}}]{lwq+25}
{Li}, Y., {Wang}, L., {Qian}, L., {et~al.} 2025, \apj, 991, 38, \dodoi{10.3847/1538-4357/add6a5}

\bibitem[{{Lin} \& {Murray}(2007)}]{2007LDM}
{Lin}, D. N.~C., \& {Murray}, S.~D. 2007, \apj, 661, 779, \dodoi{10.1086/515387}

\bibitem[{{Liu} {et~al.}(2011){Liu}, {Verbiest}, {Kramer}, {Stappers}, {van Straten}, \& {Cordes}}]{lvk+11}
{Liu}, K., {Verbiest}, J.~P.~W., {Kramer}, M., {et~al.} 2011, MNRAS, 417, 2916, \dodoi{10.1111/j.1365-2966.2011.19452.x}

\bibitem[{{Lorimer}(2008)}]{l+08}
{Lorimer}, D.~R. 2008, Living Reviews in Relativity, 11, 8, \dodoi{10.12942/lrr-2008-8}

\bibitem[{{Lorimer} \& {Kramer}(2004)}]{lk04}
{Lorimer}, D.~R., \& {Kramer}, M. 2004, {Handbook of Pulsar Astronomy}, Vol.~4 (Cambridge University Press)

\bibitem[{{Manchester} {et~al.}(2005){Manchester}, {Hobbs}, {Teoh}, \& {Hobbs}}]{mhth05}
{Manchester}, R.~N., {Hobbs}, G.~B., {Teoh}, A., \& {Hobbs}, M. 2005, Astron.~J., 129, 1993

\bibitem[{{McMillan}(2017)}]{2017MPJ}
{McMillan}, P.~J. 2017, \mnras, 465, 76, \dodoi{10.1093/mnras/stw2759}

\bibitem[{{Mortier} {et~al.}(2015){Mortier}, {Faria}, {Correia}, {Santerne}, \& {Santos}}]{mfc+15}
{Mortier}, A., {Faria}, J.~P., {Correia}, C.~M., {Santerne}, A., \& {Santos}, N.~C. 2015, \aap, 573, A101, \dodoi{10.1051/0004-6361/201424908}

\bibitem[{{Pallanca} {et~al.}(2014){Pallanca}, {Ransom}, {Ferraro}, {Dalessandro}, {Lanzoni}, {Hessels}, {Stairs}, \& {Freire}}]{prf+14}
{Pallanca}, C., {Ransom}, S.~M., {Ferraro}, F.~R., {et~al.} 2014, ApJ, 795, 29, \dodoi{10.1088/0004-637X/795/1/29}

\bibitem[{{Park} {et~al.}(2021){Park}, {Folkner}, {Williams}, \& {Boggs}}]{pfwb21}
{Park}, R.~S., {Folkner}, W.~M., {Williams}, J.~G., \& {Boggs}, D.~H. 2021, \aj, 161, 105, \dodoi{10.3847/1538-3881/abd414}

\bibitem[{Petit(2009)}]{pet09}
Petit, G. 2009, Proceedings of the International Astronomical Union, 5, 220–221, \dodoi{10.1017/S1743921310008896}

\bibitem[{{Phinney}(1992)}]{1992phinney}
{Phinney}, E.~S. 1992, Philosophical Transactions of the Royal Society of London Series A, 341, 39, \dodoi{10.1098/rsta.1992.0084}

\bibitem[{{Porayko} {et~al.}(2019){Porayko}, {Noutsos}, {Tiburzi}, {Verbiest}, {Horneffer}, {K{\"u}nsem{\"o}ller}, {Os{\l}owski}, {Kramer}, {Schnitzeler}, {Anderson}, {Br{\"u}ggen}, {Grie{\ss}meier}, {Hoeft}, {Schwarz}, {Serylak}, \& {Wucknitz}}]{pnt+19}
{Porayko}, N.~K., {Noutsos}, A., {Tiburzi}, C., {et~al.} 2019, \mnras, 483, 4100, \dodoi{10.1093/mnras/sty3324}

\bibitem[{{Rickett}(1990)}]{1990ARA&A..28..561R}
{Rickett}, B.~J. 1990, \araa, 28, 561, \dodoi{10.1146/annurev.aa.28.090190.003021}

\bibitem[{{Rickett}(1968)}]{rb+1968}
{Rickett}, B. J.~B. 1968, PhD thesis, University of Manchester, UK

\bibitem[{{Scheuer}(1968)}]{s+1968}
{Scheuer}, P.~A.~G. 1968, \nat, 218, 920, \dodoi{10.1038/218920a0}

\bibitem[{{Shklovskii}(1970)}]{1970Shklovskii}
{Shklovskii}, I.~S. 1970, \sovast, 13, 562

\bibitem[{{Stinebring} {et~al.}(2001){Stinebring}, {McLaughlin}, {Cordes}, {Becker}, {Goodman}, {Kramer}, {Sheckard}, \& {Smith}}]{Stinebring2001}
{Stinebring}, D.~R., {McLaughlin}, M.~A., {Cordes}, J.~M., {et~al.} 2001, \apjl, 549, L97, \dodoi{10.1086/319133}

\bibitem[{Tauris \& Savonije(1999)}]{ts99a}
Tauris, T.~M., \& Savonije, G.~J. 1999, Astron.~Astrophys, 350, 928

\bibitem[{Taylor(1992)}]{tay92}
Taylor, J.~H. 1992, Philos. Trans. Roy. Soc. London A, 341, 117

\bibitem[{{Thorsett} {et~al.}(1999){Thorsett}, {Arzoumanian}, {Camilo}, \& {Lyne}}]{tac+1999}
{Thorsett}, S.~E., {Arzoumanian}, Z., {Camilo}, F., \& {Lyne}, A.~G. 1999, \apj, 523, 763, \dodoi{10.1086/307771}

\bibitem[{{van Straten} \& {Bailes}(2011)}]{dspsr2011}
{van Straten}, W., \& {Bailes}, M. 2011, \pasa, 28, 1, \dodoi{10.1071/AS10021}

\bibitem[{{van Straten} {et~al.}(2012){van Straten}, {Demorest}, \& {Oslowski}}]{psrchive}
{van Straten}, W., {Demorest}, P., \& {Oslowski}, S. 2012, Astronomical Research and Technology, 9, 237.
\newblock \doarXiv{1205.6276}

\bibitem[{{Vasiliev} \& {Baumgardt}(2021)}]{gaiadr3}
{Vasiliev}, E., \& {Baumgardt}, H. 2021, \mnras, 505, 5978, \dodoi{10.1093/mnras/stab1475}

\bibitem[{{Verbiest} {et~al.}(2016){Verbiest}, {Lentati}, {Hobbs}, {van Haasteren}, {Demorest}, {Janssen}, {Wang}, {Desvignes}, {Caballero}, {Keith}, {Champion}, \& et~al.}]{vlh+16}
{Verbiest}, J.~P.~W., {Lentati}, L., {Hobbs}, G., {et~al.} 2016, MNRAS, 458, 1267, \dodoi{10.1093/mnras/stw347}

\bibitem[{{Verbunt} \& {Freire}(2014)}]{2014VF}
{Verbunt}, F., \& {Freire}, P. C.~C. 2014, \aap, 561, A11, \dodoi{10.1051/0004-6361/201321177}

\bibitem[{{Walker} {et~al.}(2004){Walker}, {Melrose}, {Stinebring}, \& {Zhang}}]{wms+04}
{Walker}, M.~A., {Melrose}, D.~B., {Stinebring}, D.~R., \& {Zhang}, C.~M. 2004, \mnras, 354, 43, \dodoi{10.1111/j.1365-2966.2004.08159.x}

\bibitem[{{Wang} {et~al.}(2020){Wang}, {Peng}, {Stappers}, {Liu}, {Keith}, {Lyne}, {Lu}, {Yu}, {Kou}, {Yan}, {Jiang}, {Jin}, {Li}, {Li}, {Qian}, {Wang}, {Yue}, {Zhang}, {Zhang}, {Zhu}, \& {FAST Collaboration}}]{wps+20}
{Wang}, L., {Peng}, B., {Stappers}, B.~W., {et~al.} 2020, ApJ, 892, 43, \dodoi{10.3847/1538-4357/ab76cc}

\bibitem[{{Wang} {et~al.}(2025){Wang}, {Yan}, {Shen}, {Lee}, {Wu}, {Zhao}, {Huang}, {Wang}, \& {Liu}}]{2025SCPMA..6839512W}
{Wang}, R., {Yan}, Z., {Shen}, Z., {et~al.} 2025, Science China Physics, Mechanics, and Astronomy, 68, 239512, \dodoi{10.1007/s11433-024-2511-6}

\bibitem[{{Widrow}(2002)}]{wm+2002}
{Widrow}, L.~M. 2002, Reviews of Modern Physics, 74, 775, \dodoi{10.1103/RevModPhys.74.775}

\bibitem[{{Wu} {et~al.}(2026){Wu}, {Wang}, {Yuan}, {L{\"u}}, {Li}, {Wang}, {Zhu}, {Manchester}, {Wang}, {Miao}, {Xue}, {Zhu}, {Shen}, {Yan}, {Wen}, {Lee}, {Zhang}, {Yao}, {Yuen}, {Wang}, {Zhao}, {Kou}, {Sun}, \& {Niu}}]{wwy2026}
{Wu}, Q., {Wang}, N., {Yuan}, J., {et~al.} 2026, Nature Astronomy, 10, 1020, \dodoi{10.1038/s41550-026-02836-3}

\bibitem[{{Yang} {et~al.}(2026){Yang}, {Han}, {Yan}, {Liu}, {Guo}, {Yang}, {Wang}, {Gu}, {Li}, {Li}, {Xu}, \& {Fu}}]{yhy+26}
{Yang}, Z.~L., {Han}, J.~L., {Yan}, Y., {et~al.} 2026, arXiv e-prints, arXiv:2608.01227, \dodoi{10.48550/arXiv.2608.01227}

\bibitem[{{Yao} {et~al.}(2021){Yao}, {Zhu}, {Manchester}, {Coles}, {Li}, {Wang}, {Kramer}, {Stinebring}, {Feng}, {Yan}, {Miao}, {Yuan}, {Wang}, \& {Lu}}]{2021NatAs...5..788Y}
{Yao}, J., {Zhu}, W., {Manchester}, R.~N., {et~al.} 2021, Nature Astronomy, 5, 788, \dodoi{10.1038/s41550-021-01360-w}

\bibitem[{{Yao} {et~al.}(2026{\natexlab{a}}){Yao}, {Zhang}, {Wolszczan}, {Coles}, {Li}, {Manchester}, {Wang}, {Niu}, {Wang}, {Kou}, \& {Yuan}}]{yzw+2026}
{Yao}, J.~M., {Zhang}, L., {Wolszczan}, A., {et~al.} 2026{\natexlab{a}}, \apj, 1006, 149, \dodoi{10.3847/1538-4357/ae7f14}

\bibitem[{{Yao} {et~al.}(2026{\natexlab{b}}){Yao}, {Kou}, {Yuan}, {Wei}, {Coles}, {Manchester}, {Wang}, {Wang}, \& {Yan}}]{yky+26}
{Yao}, J.~M., {Kou}, F.~F., {Yuan}, J.~P., {et~al.} 2026{\natexlab{b}}, arXiv e-prints, arXiv:2602.23855, \dodoi{10.48550/arXiv.2602.23855}

\bibitem[{{Yin} {et~al.}(2025){Yin}, {Wang}, {Zhang}, {Qian}, {Li}, {Liu}, {Peng}, {Dai}, {Li}, \& {Pan}}]{ywz+25}
{Yin}, D., {Wang}, L., {Zhang}, L.-y., {et~al.} 2025, \apj, 991, 177, \dodoi{10.3847/1538-4357/adfa14}

\bibitem[{{Zechmeister} \& {K{\"u}rster}(2009)}]{zk09}
{Zechmeister}, M., \& {K{\"u}rster}, M. 2009, \aap, 496, 577, \dodoi{10.1051/0004-6361:200811296}

\bibitem[{{Zhang} {et~al.}(2023){Zhang}, {Tao}, {Yuan}, {Yao}, {Wang}, {Zhi}, {Zhu}, {Shi}, {Kramer}, {Li}, {Zhang}, \& {Li}}]{zty+23}
{Zhang}, D., {Tao}, Z., {Yuan}, M., {et~al.} 2023, Science China Physics, Mechanics, and Astronomy, 66, 299511, \dodoi{10.1007/s11433-023-2138-5}

\end{thebibliography}



\end{document}